\documentclass[10pt,letterpaper]{article}
\usepackage[T1]{fontenc}
\usepackage{lmodern}
\usepackage[margin=1in]{geometry}
\usepackage{microtype}
\usepackage{mathtools}
\usepackage{amssymb}
\usepackage{graphicx}
\graphicspath{{./}{Fig/}}
\usepackage{colortbl}
\usepackage[font=small,labelfont=bf]{caption}
\usepackage[numbers,sort&compress]{natbib}
\usepackage[hidelinks]{hyperref}
\usepackage[capitalize,nameinlink]{cleveref}
\numberwithin{equation}{section}

\crefname{section}{section}{sections}
\crefname{subsection}{subsection}{subsections}
\Crefname{section}{Section}{Sections}
\Crefname{subsection}{Subsection}{Subsections}
\Crefname{figure}{Figure}{Figures}
\crefname{appendix}{Appendix}{Appendices}
\Crefname{appendix}{Appendix}{Appendices}
\crefformat{equation}{#2(#1)#3}
\crefrangeformat{equation}{#3(#1)#4--#5(#2)#6}
\crefmultiformat{equation}{#2(#1)#3}{ and #2(#1)#3}{, #2(#1)#3}{, and #2(#1)#3}
\Crefformat{equation}{#2Equation~(#1)#3}
\Crefrangeformat{equation}{Equations~#3(#1)#4--#5(#2)#6}
\Crefmultiformat{equation}{Equations~#2(#1)#3}{ and #2(#1)#3}{, #2(#1)#3}{, and #2(#1)#3}

\newcommand{\Pe}{\ensuremath{\mathrm{Pe}}}

\hypersetup{
  pdftitle={Multiscale models for polar auxin transport in plants. Part 1. Up-the-gradient transport},
  pdfauthor={A. Farman, A. T. Dawes, and B. J. Walker}
}

\begin{document}

\begin{center}
\hrule
\vspace{14pt}
{\Large\bfseries Multiscale models for polar auxin transport in plants.\\[2pt] Part 1. Up-the-gradient transport\par}
\vspace{12pt}
\hrule
\vspace{14pt}
{\large Alexis Farman$^{1}$*\hspace{9pt}$\bullet$\hspace{9pt}Adriana T. Dawes$^{2}$\hspace{9pt}$\bullet$\hspace{9pt}Benjamin J. Walker$^{1}$\par}
\vspace{10pt}
$^{1}$Department of Mathematics, University College London, London WC1H 0AY, UK\par
\vspace{10pt}
$^{2}$Department of Mathematics and Department of Molecular Genetics,\\ The Ohio State University, Columbus, OH 43210, USA\par
\vspace{10pt}
{\small\ttfamily *alexis.farman.23@ucl.ac.uk\par}
\end{center}
\vspace{6pt}

\begin{abstract}
Auxin, a hormone that guides plant development, is pumped out of cells by PIN proteins, whose position on the membrane sets the direction of transport and is itself regulated by auxin. This first part of a two-part study considers the up-the-gradient hypothesis for PIN regulation, in which cells place more PIN towards neighbours with more auxin, so that auxin is pumped up its own gradient. Part 2 treats the with-the-flux hypothesis. Here in Part 1, for a minimal discrete auxin--PIN model, we combine direct lattice analysis with a systematic discrete-to-continuum reduction to follow pattern formation across cellular, tissue and temporal scales, from smooth onset to strongly localised spikes and their slow interaction. Near onset, a distinguished continuum equation captures weak pattern development and a subcritical bifurcation. As peaks sharpen to a few cells, this description loses its asymptotic ordering and the lattice determines the spike structure. We obtain a closed-form spike profile and a reduced interaction law governing slow coarsening. We also confirm that a quasi-steady-state approximation for the PIN dynamics preserves the leading-order structure of the pattern, and changes only the number and timing of the first spikes. Our analysis identifies which stages of pattern formation admit a systematic continuum description and which require the discrete model.
\end{abstract}

\begin{quote}
\small
\textbf{Keywords:} method of multiple scales, continuum limit, asymptotic analysis, pattern formation, subcritical bifurcation

\smallskip
\textbf{MSC codes:} 92C15, 92C80, 35B36, 35B25, 39A14
\end{quote}

\section{Introduction}

\begin{figure}[h!]

  \centering
  \includegraphics[width=\textwidth]{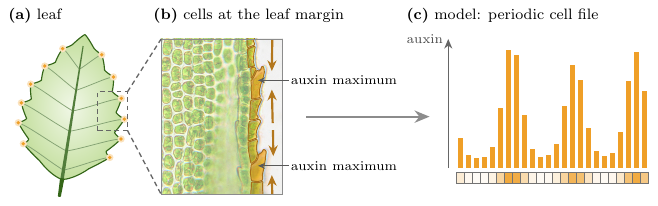}%
  \caption{\textbf{Schematic of a leaf and its cellular structure.}
  (a) At the margin of a serrated leaf, auxin maxima form at the tips of the serrations  \cite{bilsborough2011model}.
  (b) Each cell allocates more PIN to the membrane facing the neighbour with more auxin, so auxin is pumped up the gradient (schematic, drawn on a micrograph of leaf cells of the moss \emph{Bartramia pomiformis}; H.~Schachner, Wikimedia Commons, CC0~1.0).
  (c) Our model \eqref{model_nd}: a periodic file of cells; bars and shading show the auxin $a_i$ of a simulated profile with three spikes.}
  \label{fig:overview}

\end{figure}

Auxin is a hormone that regulates plant development largely through its spatial organisation. Local maxima, gradients, and transport channels contribute to processes ranging from organ initiation and branching to vascular patterning and growth
in response to directional cues such as light or gravity  \cite{gomes2021auxin,woodward2005auxin}. These spatial profiles are generated in part by polar cell-to-cell transport, mediated by auxin transporter proteins, called PINs, whose localisation on the cell membrane is itself influenced by the surrounding auxin field \cite{adamowski2015pin,cieslak2022auxin}. The resulting feedback between auxin transport and PIN polarity provides a mechanism through which local differences between neighbouring cells can be amplified into organised patterns extending across a tissue. In a serrated leaf, for example, this feedback places an auxin maximum at the tip of each serration \cite{bilsborough2011model} (\cref{fig:overview}(a,b)). At the growing shoot tip, it places the maxima that mark where new leaves and flowers form \cite{heisler2005patterns,reinhardt2003regulation}. In both cases, the auxin pattern is a set of localised, roughly evenly spaced maxima. Understanding how such cell-scale transport rules generate and sustain such large-scale spatial patterns is therefore a central question in models of polar auxin transport.

\begin{figure}[!ht]
\centering
\includegraphics[width=0.8\linewidth]{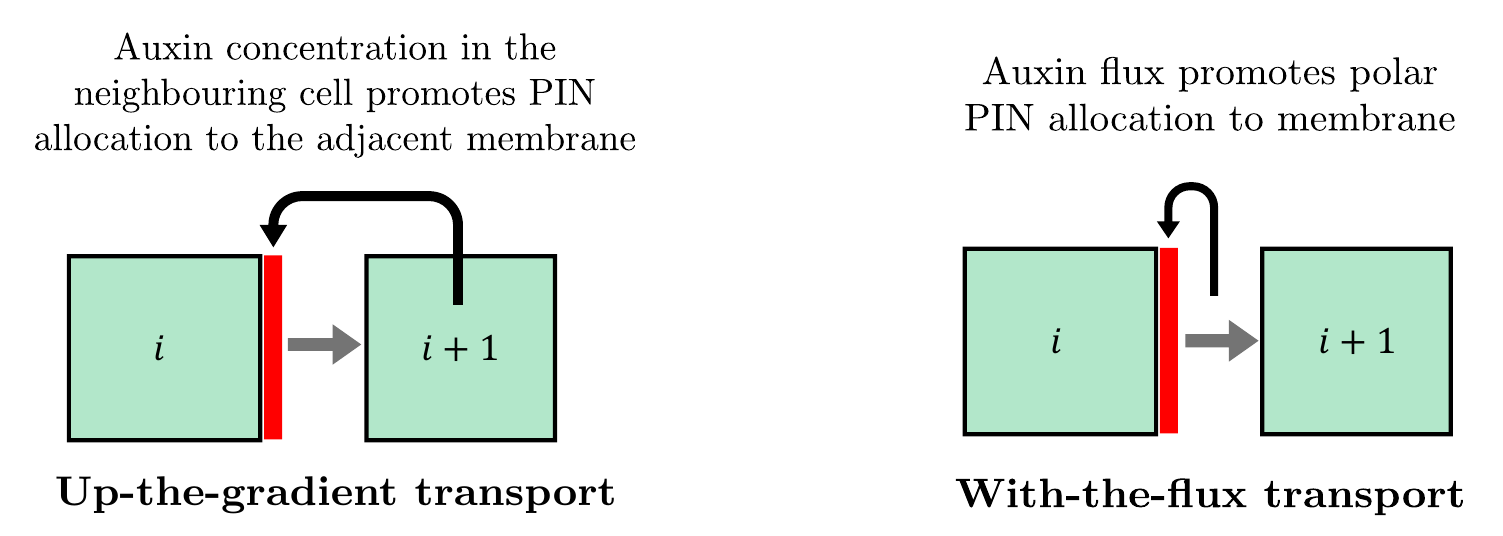}%
\caption{\textbf{Schematic comparison of the two principal auxin--PIN feedback hypotheses.} Under up-the-gradient transport, modelled here by \eqref{PIN1}, neighbouring auxin concentration (green) promotes PIN (red bar) allocation towards the adjacent cell. Under with-the-flux transport, studied in Part~2 \cite{paper2}, outgoing auxin flux promotes PIN allocation to the exporting membrane.}
\label{fig:bg_feedback}
\end{figure}

Many mathematical models of this feedback are discrete compartmental systems, in which each cell carries an auxin concentration and membrane-associated PIN variables, and transport occurs across individual cell interfaces \cite{cieslak2022auxin,kramer2008computer}. Two broad hypotheses for the regulation of PIN polarity have emerged (\cref{fig:bg_feedback}). In \emph{up-the-gradient} models, PIN is preferentially allocated towards neighbouring cells with higher auxin concentration, whereas in \emph{with-the-flux} models, allocation responds instead to the outgoing auxin flux. The former typically produces spatially separated auxin maxima and can reproduce the arrangement of leaves and flowers around the shoot tip (phyllotaxis) \cite{bayer2009integration,jonsson2006auxin,smith2006plausible}, while the latter is associated with polarised transport channels \cite{bayer2009integration,mitchison1980model}. Sahlin et al.~\cite{sahlin2009modeling} identified requirements for these patterns, including feedback from neighbouring cells and competition for a limited pool of PIN in each cell, both of which our model retains. The two hypotheses need not exclude each other: some models combine them, or produce both behaviours from a single mechanism \cite{bayer2009integration,cieslak2015auxin}. Here, we treat them as distinct mathematical hypotheses. This manuscript is the first part of a two-part study: Part 1 considers up-the-gradient transport, while Part 2 considers with-the-flux transport. Across both parts, our aim is to understand how local auxin--PIN feedback rules generate and maintain organised patterns, and how these patterns can be described across the cellular and tissue scales.

This problem is intrinsically multiscale. The polarity rules are defined at individual cell interfaces, while the patterns of biological interest extend over many cells. The separation between cell and tissue lengths therefore suggests that a coarse-grained description should be possible. However, the relevant spatial and temporal scales need not remain fixed as a pattern develops. Smooth tissue-scale variations can evolve into sharply localised structures spanning only a few cells, while the subsequent interactions and rearrangements of established structures can occur on a much slower timescale than their initial formation. A reduced description that is appropriate for one stage of the dynamics may therefore fail as the dominant spatial or temporal scale changes. This raises the question that motivates this two-part study: \emph{how do local auxin--PIN feedback rules generate and maintain organised patterns across cellular, tissue and dynamical scales, and what information must be retained to describe each regime?}

Discrete and continuum models provide complementary ways of addressing this question. Discrete formulations best retain the cellular architecture and the individual PIN populations, and are therefore naturally suited to phenomena that remain tied to the cell scale. Their analysis, however, is difficult, since they are high-dimensional and nonlinear. Numerical simulations and bifurcation analysis have revealed substantial structure in several discrete auxin transport models, including multistability and travelling waves \cite{bakker2022scaling,draelants2015localized,draelants2013numerical,feller2014pattern}. In a one-dimensional version of the model of Smith et al.~\cite{smith2006plausible}, for example, the homogeneous state loses stability either to regularly spaced peaks or to oscillations, and stationary patterns with different numbers of peaks can coexist \cite{draelants2015localized,draelants2013numerical}. Continuum descriptions instead represent auxin and polarity at the tissue scale, providing access to methods from nonlinear partial differential equations (PDEs) and asymptotic analysis, and offering a natural framework for extensions to growing or deforming tissues. Newell et al.~\cite{newell2008phyllotaxis} derived such a description from the up-the-gradient model of J{\"o}nsson et al.~\cite{jonsson2006auxin}, for patterns that vary over many cells. Assuming that PIN reaches its steady allocation instantly, they expanded the auxin equation in the cell spacing and found ordinary diffusion competing with a reverse diffusion generated by polar transport. Band and King~\cite{BandKing2012} used asymptotic methods to reduce a cell-based model of auxin transport in the root to a continuum description that links membrane carriers to the tissue-scale flux. Continuum, homogenised and graph-limit descriptions of auxin transport have also been developed from a range of underlying mechanisms \cite{chavarria2010homogenization,haskovec2019auxin}. However, when pattern formation moves between tissue-scale and cell-scale regimes, it is not obvious a priori which features of the discrete dynamics survive coarse-graining and which depend essentially on the cellular description.

A second scale separation arises from the dynamics of PIN localisation itself. PIN proteins cycle between intracellular and membrane-associated pools and can relocalise in response to changes in their cellular environment \cite{adamowski2015pin,geldner2001auxin}. If this redistribution is sufficiently rapid compared with the evolution of the auxin pattern, the membrane PIN populations may be approximated by their instantaneous quasi-steady values, substantially reducing the dimensionality of the model. Some models evolve PIN dynamically \cite{jonsson2006auxin}, whereas others set it algebraically from the instantaneous auxin distribution \cite{bayer2009integration,bilsborough2011model,smith2006plausible}. Such a quasi-steady-state approximation (QSSA), however, is a timescale assumption rather than a consequence of coarse-graining alone.

In this first part, we address these questions for a minimal one-dimensional model of up-the-gradient transport, posed on a periodic file of cells (\cref{fig:overview}(c)). We ask two related questions. First, how does up-the-gradient feedback generate spatial patterns, and how do those patterns evolve on the tissue scale and on the localised cell scale? Second, which aspects of these patterns can be represented by a coarse-grained tissue-scale description, and which retain a dependence on the underlying cellular lattice?

To address these questions, we combine direct analysis of the discrete system with continuum reductions derived from it. We first introduce and nondimensionalise the minimal up-the-gradient auxin--PIN model in \cref{discrete_model} and discuss representative parameter ranges. In \cref{analysis_discrete}, we then analyse the discrete system to determine when the homogeneous state becomes unstable, which spatial scale is initially selected and how quickly the pattern forms. Close to onset, where the variation extends over many cells, we derive, in \cref{sec:continuous_model}, a controlled continuum description using the discrete method of multiple scales \cite{Agostinelli2026, HallLustri2016, Hoppensteadt1977}, which has previously been used to coarse-grain pattern formation on cellular lattices \cite{ODeaKing2011}. As the peaks sharpen to the cellular scale, this smooth description loses its asymptotic ordering and we return to the discrete model in \cref{cell_scale_spike} to determine the localised spike structure and its subsequent slow coarsening. This allows us to identify not only what survives coarse-graining, but also which reduced description is appropriate at each stage of pattern formation. In doing so, we also confirm that the QSSA does not change the leading-order structure of the pattern. Finally, \cref{sec:summary} summarises our findings, and \cref{discussion} discusses their implications in the context of the broader literature.

\section{A minimal discrete model of up-the-gradient transport}
\label{discrete_model}
\subsection{Discrete model development}

\begin{figure}[!ht]
    \centering
    \includegraphics[width=.91\linewidth]{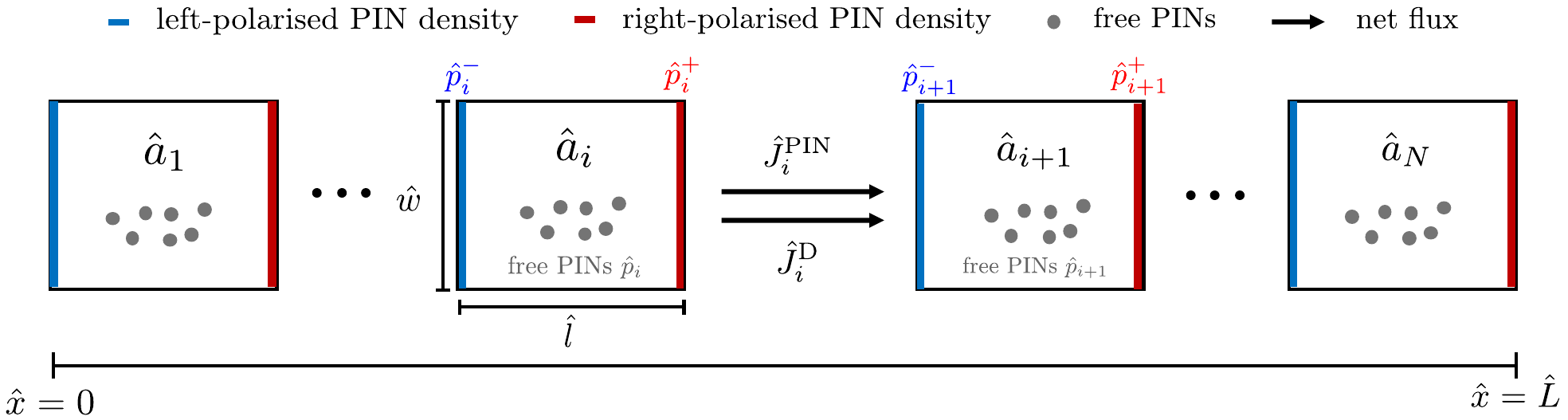}%
\caption{\textbf{Schematic of the discrete model given by equations \eqref{dimode} and \eqref{PIN1}.} Cells of length $\hat l$ and width $\hat w$ form a periodic file of length $\hat L$. Cell $i$ contains auxin $\hat a_i$, free PIN $\hat p_i$ and membrane-bound PIN $\hat p_i^\pm$. Auxin crosses each interface through diffusive and PIN-mediated fluxes \eqref{eq:dimensional_fluxes}. Under the up-the-gradient hypothesis, recruitment to each membrane is proportional to the neighbouring auxin concentration.}
\label{fig:discrete_model_schematic}
\end{figure}

Consider a one-dimensional file of $N$ cells, with index $i\in\{1,\ldots,N\}$, illustrated in \cref{fig:discrete_model_schematic}. Each cell $i$ carries four state variables: the auxin concentration $\hat{a}_i$, the allocated PINs $\hat{p}^{+}_i$ and $\hat{p}^{-}_i$ on the membranes facing cells $i+1$ and $i-1$, respectively, and the internal free-PIN pool $\hat{p}_i$, not currently allocated to either membrane face. We assume that the total PIN content $\hat{P} = \hat{p}_i+\hat{p}^{+}_i+\hat{p}^{-}_i$ is fixed in time and uniform across cells. Therefore, PINs cycle between the cytosolic pool and the two membranes without production or degradation, providing a minimal representation of the rapid intracellular cycling and relocalisation of PIN proteins observed experimentally \cite{adamowski2015pin,geldner2001auxin}. We further assume that all intercellular auxin transport is captured by the effective transport laws introduced below, so we do not include the extracellular space as a separate compartment.
The net auxin flux from cell $i$ to cell $i+1$ is decomposed into a \textit{diffusive} component $\hat J^{\mathrm{D}}$, representing passive and non-polar carrier-mediated transport, and an \textit{active} component $\hat J^\text{PIN}$ representing efflux mediated by polarly localised PIN:
\begin{equation}
\hat J_i^{\mathrm{D}}=-\frac{\hat D}{\hat l}(\hat a_{i+1}-\hat a_i),
\qquad
\hat J_i^{\mathrm{PIN}}=\hat\nu(\hat p_i^+\hat a_i-\hat p_{i+1}^-\hat a_{i+1}).
\label{eq:dimensional_fluxes}
\end{equation}
Here, $\hat D$ represents passive and non-polar carrier-mediated transport, and $\hat\nu\hat P$ is the maximal effective PIN-mediated transport velocity. For cells of length $\hat l$, conservation of auxin gives
\begin{equation}\label{dimode}
   \hat{l}\frac{d \hat{a}_i}{d \hat{t}}=  \frac{\hat{D}}{\hat{l}} (\hat{a}_{i-1} - 2 \hat{a}_i + \hat{a}_{i+1}) + \hat{\nu} (\hat{p}_{i-1}^+ \hat{a}_{i-1} -(\hat{p}_i^+ +\hat{p}_i^-) \hat{a}_i + \hat{p}_{i+1}^- \hat{a}_{i+1}).
\end{equation}
The auxin governing equation \eqref{dimode} is coupled to the PIN allocation and deallocation dynamics. Under the up-the-gradient hypothesis, the rate at which free PINs in cell $i$ are recruited to the membrane facing cell $i\pm 1$ is an increasing function of the auxin concentration in that neighbouring cell, while deallocation occurs at a fixed rate $\hat{\delta}$ \cite{jonsson2006auxin}. We assume linear up-the-gradient recruitment: free PIN is allocated to the membrane facing cell $i\pm1$ at rate $\hat\gamma\hat a_{i\pm1}$. The PIN equations are
\begin{equation}\label{PIN1}
    \frac{d\hat{p}_i^{\pm}}{d\hat{t}} = \hat{\gamma} \hat{a}_{i \pm 1}   \hat{p}_i - \hat{\delta} \hat{p}_i^{\pm},
    \qquad
    \frac{d\hat{p}_i}{d\hat{t}} = - \left(  \frac{d\hat{p}_i^{+}}{d\hat{t}} + \frac{d\hat{p}_i^{-}}{d\hat{t}}  \right).
\end{equation}
Eliminating the free PIN variable, \cref{PIN1} can then be recast as
\begin{equation} \label{PIN2}
    \frac{d\hat{p}_i^{\pm}}{d\hat{t}} = \hat{\gamma} \hat{a}_{i \pm 1} \left(\hat{P}-\hat{p}^+_i - \hat{p}^-_i\right) - \hat{\delta} \hat{p}_i^{\pm},
\end{equation}
with $\hat p_i=\hat P-\hat p_i^+-\hat p_i^-$. We close the model by prescribing the initial conditions $\hat a_i(0)=\hat a_{i,0}$ and $\hat p_i^\pm(0)=\hat p_{i,0}^\pm$, and imposing periodic boundary conditions.

\subsection{Nondimensionalisation and parameter values}
\label{nondimensionalisation}

Let $\hat L=N\hat l$ be the tissue length and $\hat A$ a characteristic auxin concentration. We nondimensionalise using the macroscopic diffusive timescale $\hat T=\hat L^2/\hat D$ and introduce the following scalings
\begin{equation}
\hat t=\hat Tt,\qquad \hat a_i=\hat A a_i,\qquad \hat p_i^\pm=\hat Pp_i^\pm,
\qquad
\epsilon=\frac{\hat l}{\hat L}=\frac1N\ll1.
\label{eq:dimensionless_scalings}
\end{equation}
Substituting \eqref{eq:dimensionless_scalings} into \eqref{dimode} and \eqref{PIN2} gives the dimensionless model
\begin{subequations}\label{model_nd}
\begin{align}
    \epsilon^2 \frac{d a_i}{d t} &= {a}_{i-1} - 2 {a}_i + {a}_{i+1} + \Pe ({p}_{i-1}^+ {a}_{i-1} -({p}_i^+ +{p}_i^-) {a}_i + {p}_{i+1}^- {a}_{i+1}), \label{auxin_nd}\\
    \epsilon^2 \frac{d{p}_i^{\pm}}{d{t}} &= {\gamma}   {a}_{i \pm 1} (1- p_i^+ - p_i^-)- {\delta} {p}_i^{\pm}, \label{pin_nd}
\end{align}
\end{subequations}
with $p_i=1-p_i^+-p_i^-$, and where we have defined the dimensionless parameter groupings
\begin{equation}
\Pe  =\frac{\hat l\hat\nu\hat P}{\hat D},\qquad
\gamma=\frac{\hat\gamma\hat A\hat l^2}{\hat D},\qquad
\delta=\frac{\hat\delta\hat l^2}{\hat D}.
\label{nd_groups}
\end{equation}
The P\'eclet number $\Pe  $ measures the strength of PIN-mediated active transport relative to diffusive transport. It increases with the PIN content $\hat P$, assumed uniform across all cells, and with cell length $\hat l$. The rates $\gamma$ and $\delta$ compare PIN recruitment and removal with the rate $\hat D/ \hat l^2$ at which diffusion exchanges auxin between neighbouring cells. For the analysis below, we often use the symmetric and antisymmetric membrane variables $\bar p_i=(p_i^++p_i^-)/2$ and $m_i=p_i^+-p_i^-$. Their equivalent governing equations are given in \cref{app:linear_stability}. \Cref{tab:biological_parameter_values} gives representative ranges for the effective auxin transport and PIN cycling rates. For simplicity, we set $\hat A=1$ in the chosen concentration units.

\begin{table}[h!]
\centering
\caption{Representative dimensional values used to estimate the dimensionless parameters \eqref{nd_groups}.}
\label{tab:biological_parameter_values}
\small

\begingroup
\setlength{\tabcolsep}{2pt}
\renewcommand{\arraystretch}{1.15}

\begin{tabular}{
@{}
p{0.30\linewidth}
p{0.69\linewidth}
@{}
}
\hline
\raggedright
\textbf{Quantity and representative range}
&
\textbf{Basis and interpretation}
\tabularnewline
\hline
\noalign{\vskip 0.3em}

\raggedright
Cell length:
$\hat l=10$--$100\,\mu\mathrm{m}$
&
\raggedright
Broad interval spanning short meristematic cells and longer cells in the elongation zone of the \textit{Arabidopsis} root \cite{Verbelen2006}.
\tabularnewline[0.3em]
\arrayrulecolor[gray]{0.8}\hline\arrayrulecolor{black}
\noalign{\vskip 0.3em}

\raggedright
Effective non-polar transport:
$\hat D=10$--$60\,\mu\mathrm{m}^2\,\mathrm{s}^{-1}$

Reference:
$\hat D_{\mathrm{ref}}
=30\,\mu\mathrm{m}^2\,\mathrm{s}^{-1}$
&
\raggedright
Motivated by the cell-wall diffusion measurements of
Kramer et al.~\cite{Kramer2007} and the value used by
Band and King~\cite{BandKing2012}. In the present model, $\hat D$ combines several
non-polar intercellular transport processes.
\tabularnewline[0.3em]
\arrayrulecolor[gray]{0.8}\hline\arrayrulecolor{black}
\noalign{\vskip 0.3em}

\raggedright
Maximum PIN-mediated velocity:
$\hat\nu\hat P
=0.5$--$5\,\mu\mathrm{m}\,\mathrm{s}^{-1}$
&
\raggedright
Representative modelling interval based on the membrane permeabilities used
by Band and King~\cite{BandKing2012} and Laskowski et al.~\cite{Laskowski2008}.
\tabularnewline[0.3em]
\arrayrulecolor[gray]{0.8}\hline\arrayrulecolor{black}
\noalign{\vskip 0.3em}

\raggedright
PIN recruitment and removal:
$\hat\gamma\hat A,\hat\delta
=5$--$400\,\mathrm{h}^{-1}$
&
\raggedright
The slower rates match minute-scale PIN relocalisation following a change in orientation due to gravity \cite{Friml2002}. Faster rates are included to
examine the validity of the quasi-steady-state approximation.
\tabularnewline[0.3em]
\arrayrulecolor[gray]{0.8}\hline\arrayrulecolor{black}
\noalign{\vskip 0.3em}

\raggedright
Domain length, number of cells:
$N=50$--$400$

Reference:
$N=200$
&
\raggedright
Files in developing tissues contain a few tens of cells: about 40--100 in a cortical file of the \textit{Arabidopsis} root meristem \cite{dubrovsky2000pericycle}. At the cell lengths above, files spanning millimetres to a centimetre contain hundreds. We take
$N\ge 50$ to keep cell and tissue scales separated.
\tabularnewline[0.3em]
\hline
\end{tabular}

\endgroup
\end{table}

With $\hat D_{\mathrm{ref}}=30\,\mu\mathrm{m}^2\,\mathrm{s}^{-1}$, these ranges give $0.17\lesssim\Pe  \lesssim16.7$, or $0.08\lesssim\Pe  \lesssim50$ when the full diffusivity range is used. The corresponding range for the PIN allocation and deallocation rates is $4.6\times10^{-3}\lesssim\gamma,\delta\lesssim37$. We treat $\Pe  $ as a control parameter and use $\gamma=\delta=1$ as a reference, varying their common magnitude in \cref{sec:qssa_validity}. With the reference diffusivity, this choice corresponds to PIN-relaxation times from seconds to minutes across the stated cell-length range.

\section{Patterning in the discrete model}
\label{analysis_discrete}
\subsection{Pattern formation across timescales}
\label{dynamics}

\begin{figure}[h!]
\centering
\includegraphics[width=.99\linewidth]{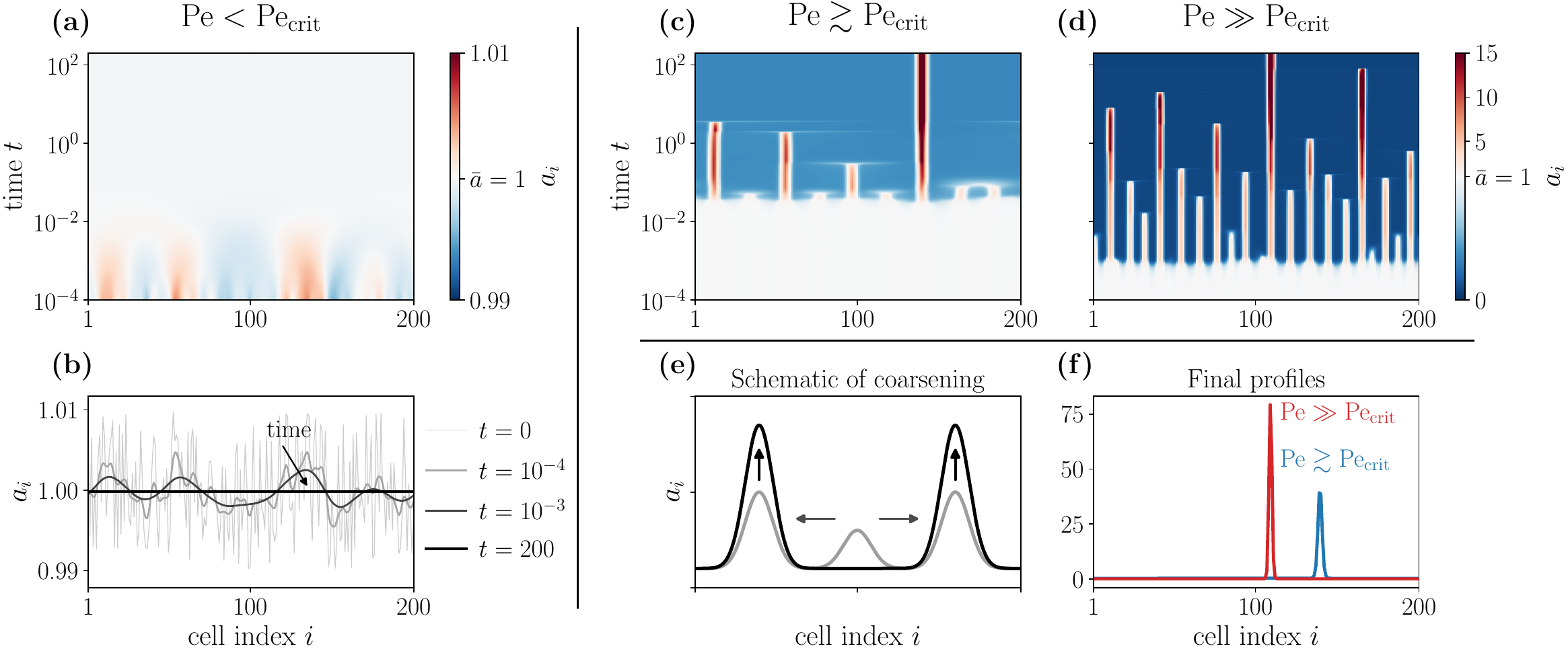}%
\caption{\textbf{Dynamics of the discrete-model equations \eqref{model_nd}} for $(\gamma,\delta,\bar a)=(1,1,1)$ and $N=200$, from identical (spatially random) small perturbations. \textbf{(a,b) Below onset}, $\Pe=1.5$. (a) Kymograph (space-time heat map) of $a_i(t)$ on a logarithmic time axis, with a diverging colourmap centred on $\bar a$. Perturbations decay to the stable state $a_i \equiv \bar{a}$. (b) Snapshots of $a_i$ at $t=0$ and two intermediate times (greyscale, lighter to darker) and at $t_{\max}$ (black). \textbf{(c) Near onset,} $\Pe=5\gtrsim\Pe_{\mathrm{crit}}$, where $\Pe_{\mathrm{crit}}\simeq4.5$ is given by \eqref{eq:Pe-crit-analytical}. Kymograph of the auxin concentration. A multi-spike pattern emerges, coarsens through a sequence of spike losses, and settles on a single spike. \textbf{(d) Far above threshold,} $\Pe=15\gg\Pe_{\mathrm{crit}}$. Kymograph of the auxin concentration. Higher $\Pe$ values yield faster pattern formation with a denser initial spike pattern and slower coarsening. \textbf{(e) Schematic illustration} of one coarsening event (\cref{sec:spike_coarsening}): of three spikes (grey), the smaller central one shrinks; the two edge spikes grow and survive (black). \textbf{(f) Final-profile comparison} of the converged single-spike states for $\Pe=5$ (blue) and $\Pe=15$ (red), analysed in \cref{large_amplitude_spikes}.}
\label{fig:dynamics_kymograph}
\end{figure}

We start by carrying out numerical simulations of the discrete model \eqref{model_nd}, using the reference values $(\gamma,\delta,\bar a)=(1,1,1)$ and varying $\Pe  $ as the principal pattern-forming control parameter. These simulations reveal two qualitatively distinct long-time behaviours, illustrated in \cref{fig:dynamics_kymograph}. Below an apparent instability threshold, which we explore analytically in \cref{near_onset}, small perturbations of the homogeneous state decay. Above this threshold, a spatially non-uniform auxin profile develops, sharpens into a multi-peak pattern, and subsequently coarsens on a much slower timescale. These emergent behaviours motivate the analyses that follow: \cref{near_onset} characterises the initial instability, \cref{sec:continuous_model} develops its continuum description while the pattern remains smooth, and \cref{cell_scale_spike} returns to the discrete model once the spikes become localised on the cell scale.

Owing to the periodic boundary conditions, global mass conservation gives $d(\sum_i a_i)/dt = 0$. Hence, the spatial mean $\bar{a} \coloneqq N^{-1}\sum_{i=1}^{N} a_i$ is preserved by the dynamics. For sufficiently small $\Pe  $, perturbations decay and the system relaxes to this average auxin concentration everywhere, with $a_i \equiv \bar{a}$ and homogeneous, unpolarised PIN given by $p_i^+ \equiv p_i^- \equiv \gamma\bar{a} / (2\gamma\bar{a}+\delta)$. Since allocation to the left and right faces is equal, the net PIN polarity vanishes and, at this homogeneous state, the opposing PIN-mediated auxin fluxes balance. An example of this is shown in \cref{fig:dynamics_kymograph}(a,b).

For sufficiently large $\Pe  $, the homogeneous state is unstable to small perturbations and a spatially non-uniform pattern develops. The value of the linear threshold $\Pe_{\rm crit}$ at which the homogeneous state first becomes unstable to small perturbations is determined in \cref{near_onset}. Pattern development then proceeds in two distinct stages shown in \cref{fig:dynamics_kymograph}(c,d). First, an initially smooth spatial perturbation grows and sharpens into an array of localised peaks. The peaks then interact on a much slower timescale, with successive losses of smaller peaks reducing the pattern to fewer, larger spikes. A schematic illustration of a coarsening event is shown in \cref{fig:dynamics_kymograph}(e). For the initial conditions considered here, this coarsening cascade eventually produces a single-spike state. Larger values of $\Pe  $ produce denser and sharper initial spikes that emerge faster, coarsen more slowly, and have a higher final amplitude, as shown in \cref{fig:dynamics_kymograph}(f). The dynamics therefore move from a many-cell, approximately smooth pattern near onset to strongly localised cell-scale structures, before entering a slow interaction regime. For example, with $N=200$ cells of length $10\,\mu\mathrm{m}$, one unit of $t$ is $\hat L^2/\hat D_{\mathrm{ref}}\approx1.5$ days, so the maxima of \cref{fig:dynamics_kymograph}(c,d) form within minutes to an hour, but coarsening to a single maximum takes days to months. Well-separated maxima could therefore persist long enough \textit{in vivo} to mark sites of outgrowth, such as new organs at the shoot apex or serrations at the leaf margin \cite{bilsborough2011model,heisler2005patterns,reinhardt2003regulation}.

\subsection{Linear stability and pattern selection}
\label{near_onset}
We first analyse the early pattern-forming stage, while perturbations from the homogeneous state remain small. A linear stability analysis determines when this state loses stability, which spatial scale is initially selected and how quickly the pattern forms. Linearising the discrete model \eqref{model_nd} about the homogeneous state and seeking perturbations proportional to $\exp(\sigma t+\iota ki)$, where $\iota^2= -1$, $\sigma$ is the growth rate and $k$ the lattice wavenumber, gives the cubic dispersion relation
\begin{equation}
    \label{eq:cubic-dispersion-summary}
    (\epsilon^2\sigma)^3 + a(k)(\epsilon^2\sigma)^2 + b(k)\epsilon^2\sigma + c(k) = 0.
\end{equation}
The $k$-dependent coefficients $a,b,c$ are given in \cref{app:linear_stability}. Since $a,b>0$ and $ab>c$ for all positive parameters, the Routh--Hurwitz criterion shows that the loss of stability of the homogeneous state occurs when $c=c(k)$ changes sign. To see which perturbations destabilise fastest, consider the three roots of \eqref{eq:cubic-dispersion-summary} at $k=0$. Two of them, $\epsilon^2\sigma=-\delta$ and $\epsilon^2\sigma=-(2\gamma\bar a+\delta)$, describe the relaxation of PIN and are negative, while the third vanishes because total auxin is conserved. Near $k = 0$, instability therefore arises from this third root, which governs the slow auxin dynamics. A long-wave expansion of this root gives
\begin{equation}
\label{eq:slow-branch-near-onset}
    \epsilon^2\sigma_{\rm slow}(k) = c_2(\bar a)k^2 + c_4(\bar a)k^4 + \mathcal{O}(k^6), \qquad c_2(\bar a) = \frac{ 2\Pe    \gamma^2\bar a^2 }{ (\delta+2\gamma\bar a)^2 } -1.
\end{equation}
The homogeneous state therefore loses long-wave stability when $c_2$ changes sign, which gives the infinite-domain critical Péclet number
\begin{equation}
    \label{eq:Pe-crit-analytical}
    \Pe  _{\rm crit,\infty} = \frac{ (\delta+2\gamma\bar a)^2 }{ 2\gamma^2\bar a^2 } = \frac12 \left( 2+\frac{\kappa}{\bar a} \right)^2, \qquad \kappa\coloneqq\frac{\delta}{\gamma},
\end{equation}
above which the homogeneous state is unstable.  Writing $f=2\bar a/(2\bar a+\kappa)$ for the fraction of each cell's PIN at the membrane in the homogeneous state, the threshold becomes $\Pe_{\mathrm{crit},\infty}=2/f^2$. Even with all PIN at the membrane ($f=1$), patterning therefore needs active transport to be more than twice as strong as passive transport. This reflects the two membrane faces competing for the common intracellular PIN pool. On a periodic lattice of $N$ cells, the admissible wavenumbers are $k_n=2\pi n/N$. The spatially uniform mode $n=0$ is neutral because total auxin is conserved, so the first possible pattern-forming mode is $k_1=2\pi/N$. Setting $c(k_1)=0$ gives the corresponding finite-domain threshold
\begin{equation}
    \Pe  _{\mathrm{crit},N} =\frac{\Pe  _{\mathrm{crit},\infty}}{\cos(2\pi/N)}   =\Pe  _{\mathrm{crit},\infty}+\mathcal{O}(N^{-2}),\qquad N\gg1.
    \label{eq:finite_discrete_threshold}
\end{equation}
For the reference value $N=200$, the two thresholds nearly coincide. We retain the distinction, but label the onset of instability simply by $\Pe_{\rm crit}$ in figures.

\begin{figure}[!ht]
\centering
\includegraphics[width=\linewidth]{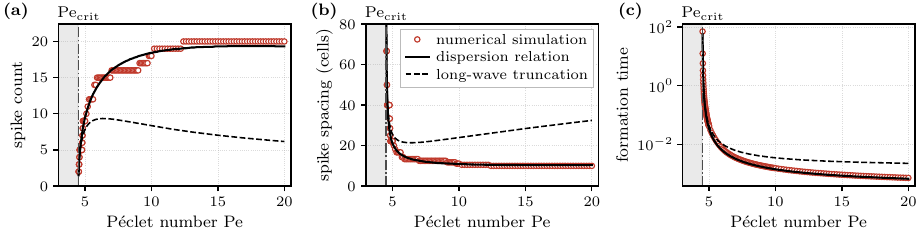}%
\caption{\textbf{Linear pattern-selection predictions and direct simulations.} Here, $(\gamma,\delta,\bar a)=(1,1,1)$ and $N=200$. \textbf{(a)} Initial spike count $n_*$. \textbf{(b)} Spacing $\ell_*=N/n_*$ in cells. \textbf{(c)} Formation time \eqref{eq:t-pattern} on a logarithmic axis, the time when $\max_i a_i-\min_i a_i$ first crosses a threshold $A_* = 0.3$. Red markers are simulations of \eqref{model_nd} from uniform random perturbations of amplitude $A_0=10^{-3}$; solid black curves use the fastest admissible mode of \eqref{eq:cubic-dispersion-summary}; dashed black curves use the long-wave approximation \eqref{eq:slow-branch-near-onset}. The vertical line marks $\Pe_{\mathrm{crit}}\simeq4.5$, given by \eqref{eq:Pe-crit-analytical}, and grey shading marks $\Pe<\Pe_{\mathrm{crit}}$.}
\label{fig:spike_count}
\end{figure}

To predict the spacing of the first peaks, and explain why the first auxin peaks appear sooner and closer together as $\Pe  $ increases above onset (see  \cref{fig:dynamics_kymograph}(c,d)), we seek the fastest-growing mode of the initial perturbation. Treating $k$ as continuous on a sufficiently long file, maximising the long-wave growth rate \eqref{eq:slow-branch-near-onset} gives $k_*^2 \simeq -c_2/(2c_4)$. Just above onset, $c_2=\Pe/\Pe_{\mathrm{crit},\infty}-1$ is small and positive and to leading order we may use the value $c_4 = -1/2$ at onset (\cref{app:linear_stability}). Hence, the selected wavenumber and its growth rate satisfy
\begin{equation}
    k_*^2 \sim c_2 = \frac{\Pe  }{\Pe  _{\mathrm{crit},\infty}}-1, \qquad \sigma_{\max} \sim \frac{N^2}{2} c_2^2 .
    \label{eq:selected_onset_scales}
\end{equation}
If the selected mode grows from amplitude $A_0$ to a prescribed visible amplitude $A_*$ during the linear stage, the estimated formation time is
\begin{equation}
    t_{\rm pattern} \simeq \frac{\log(A_*/A_0)}{\sigma_{\max}}, \qquad \hat t_{\rm pattern} \sim \frac{2\hat l^2}{\hat D}  \frac{\log(A_*/A_0)}{c_2^2}.
    \label{eq:t-pattern}
\end{equation}
Thus, the dimensional formation time is set by the cell-scale transport time $\hat l^2/\hat D$ and the distance from onset.

For the finite lattice, we evaluate the full dispersion relation at the admissible non-zero wavenumbers $k_n=2\pi n/N$ and define $n_*$ to be the mode index with the largest real growth rate. The corresponding predicted initial spike count is $n_*$, with inter-spike spacing $\ell_*=N/n_*$. We plot $n_*, \ell_*$ and $t_\text{pattern}$ in \cref{fig:spike_count}. The full dispersion relation captures the initial peak count, spacing and formation time observed in simulations across the range of $\Pe  $ shown in \cref{fig:spike_count}. Near onset, the fastest-growing wavelength spans many cells and the long-wave approximation agrees closely with the full dispersion relation. Farther above onset, the selected lattice wavenumber becomes $\mathcal{O}(1)$ and the small-$k$ expansion loses accuracy.

\section{Continuum limits of the discrete auxin--PIN model}
\label{sec:continuous_model}
\subsection{Auxin PDEs from the discrete method of multiple scales}
\label{sec:utg_dms_derivation}

The separation between cell size and pattern wavelength near onset suggests that continuum equations for auxin could describe how the pattern develops beyond the initial stage of linear growth. To derive such an equation while retaining the effects of cell-to-cell transport, we use the discrete method of multiple scales \cite{chapman2017effective}. This method retains the cell index $i$ as an independent short-scale variable and expands any dependence on a long-scale spatial variable. We first write the discrete model in conservative flux form: in terms of the mean membrane PIN density $\bar p_i$ and polarity $m_i$, the flux and conservation law are
\begin{equation}
\label{eq:utg_dms_flux_pm}
    J_i = a_i-a_{i+1} + \Pe   \left[(a\bar p)_i-(a\bar p)_{i+1}+\frac{(am)_i+(am)_{i+1}}{2} \right], \qquad \epsilon^2\frac{\mathrm da_i}{\mathrm dt} = J_{i-1}-J_i.
\end{equation}
We introduce variables $x=\epsilon i$ and $T_\alpha = \epsilon^{-\alpha}t$ with $\alpha$ initially undetermined, and write
\begin{equation}
\label{eq:utg_dms_two_scales}
    a_i(t) \equiv a_i(x,T_\alpha), \qquad \bar p_i(t) \equiv \bar p_i(x,T_\alpha), \qquad m_i(t) \equiv m_i(x,T_\alpha),
\end{equation}
with expansions
\begin{equation}
\label{eq:utg_dms_expansions}
    a_i = a_i^{(0)} + \epsilon a_i^{(1)} + \epsilon^2a_i^{(2)} + \epsilon^3a_i^{(3)} +\cdots,
\end{equation}
and similarly for $\bar p_i,m_i,J_i$, with expansion coefficients independent of $\epsilon$. The conservation equations are written in this notation and expanded in powers of $\epsilon$ in \cref{app:dms_details}.

To describe evolution slower than the cell-scale relaxation time, we take $\alpha<2$. The leading-order short-scale balance then requires the flux to be independent of the cell index, $J^{(0)}_i = J^{(0)}(x,T_\alpha)$. A constant flux does not, however, require the auxin concentration $a_i^{(0)}$ to be uniform on the short scale. In fact, the up-the-gradient system also admits states that vary from cell to cell, which we derive and analyse in \cref{cell_scale_spike}. Here, we are interested in the early pattern of \cref{near_onset}, which varies over many cells, so we select the one-cell-periodic branch of auxin solutions. On this branch, $a_i^{(0)}=a^{(0)}(x,T_\alpha)$ is uniform on the short scale and varies in space only through the tissue-scale variable $x$. Writing $\Lambda=2a^{(0)}+\kappa$, the leading-order PIN state is $\bar p^{(0)}=a^{(0)}/\Lambda$ and $m^{(0)}=0$. Each cell is therefore unpolarised, the PIN-mediated fluxes across each interface cancel, and $J^{(0)}=0$. The auxin dynamics are thus set by the first correction, at order $\epsilon$. At this next order, a gradient in $a^{(0)}$ polarises each cell towards its neighbour with more auxin, $m^{(1)} = 2a^{(0)}_x/ \Lambda$ (\cref{app:dms_details}), and
produces the flux
\begin{equation}
\label{eq:utg_dms_J1}
    J^{(1)} = -D(a^{(0)})a_x^{(0)}, \qquad   D(u) \coloneqq 1- \frac{2 \Pe u^2} {(2u+\kappa)^2}.
\end{equation}
In the conservation law \eqref{eq:dms_conservation_expansion}, the right-hand side vanishes at $\mathcal{O}(1)$ and $\mathcal{O}(\epsilon)$, since $J^{(0)}=0$ and $J^{(1)}$ is independent of the short scale $i$, so that the net flux into each cell, $\mathcal{D}J^{(1)}_i\coloneqq J^{(1)}_{i-1}-J^{(1)}_i$, vanishes. At $\mathcal{O}(\epsilon^2)$, the solvability condition removes the short-scale difference $\mathcal{D}J^{(2)}_i$ and leaves $-\partial_xJ^{(1)}$. Balancing this against the time derivative $\epsilon^{2-\alpha}\partial_{T_\alpha}a^{(0)}$ fixes $\alpha=0$, so
\begin{equation}
\label{eq:utg_dms_a0}
    a_t^{(0)} = \partial_x \left[ D(a^{(0)})a_x^{(0)} \right].
\end{equation}
This is a nonlinear diffusion equation for the leading-order auxin concentration, with the effective diffusivity capturing competition between linear diffusion and PIN-mediated up-the-gradient transport. Evaluated at a homogeneous profile $\bar a$, the diffusivity $D$ changes sign at
\begin{equation}
    \Pe  _{\mathrm{crit}, \infty} = \frac{(2\bar a+\kappa)^2}{2\bar a^2},
\end{equation}
which is the long-wave threshold \eqref{eq:Pe-crit-analytical} obtained directly from the discrete dispersion relation in \cref{near_onset}.

\Cref{eq:utg_dms_a0} is the leading-order equation for the auxin evolution in terms of $\epsilon$. To determine how finite cell length and delayed PIN redistribution modify this transport law, we continue the expansion. At $\mathcal{O}(\epsilon^3)$, the solvability condition gives the homogeneous linear equation \eqref{eq:a1_equation} for $a^{(1)}$. For $\epsilon$-independent initial data, its solution is $a^{(1)}=0$, and this solution is unique when $D>0$. Therefore, the first non-zero correction to $a^{(0)}$ is $\epsilon^2 a^{(2)}$. Its equation follows from the solvability condition at $\mathcal{O}(\epsilon^4)$:
\begin{align}
    a_t^{(2)} = \partial_x \Bigg[ \partial_{x} \left[ D(a^{(0)})a^{(2)} \right] + \mathcal K[a^{(0)}] + \Pe   \left( \Theta(a^{(0)})a_{xt}^{(0)} - \Xi(a^{(0)})a_x^{(0)}a_t^{(0)} \right) \Bigg].
\label{eq:utg_dms_a2}
\end{align}
Here, $\Theta$ and $\Xi$ contain the first effects of finite-rate PIN relaxation, while $\mathcal K$ contains the rest of the higher-order correction terms. Their explicit definitions are given by \eqref{eq:utg_dms_K}--\eqref{eq:utg_dms_Theta} in \cref{app:dms_details}. Imposing the QSSA removes only $\Theta$ and $\Xi$, so it leaves the leading-order equation \eqref{eq:utg_dms_a0} unchanged. All time derivatives in the forcing are evaluated at $a^{(0)}$, so \eqref{eq:utg_dms_a2} is a linear forced equation for $a^{(2)}$. Together, \eqref{eq:utg_dms_a0} and \eqref{eq:utg_dms_a2} form the continuum model up to $\mathcal{O}(\epsilon^2)$, and the auxin field has the formal expansion
\begin{equation}
\label{eq:utg_dms_auxin_expansion_final}
    a(x,t;\epsilon) = a^{(0)}(x,t) + \epsilon^2a^{(2)}(x,t) + \mathcal{O}(\epsilon^3).
\end{equation}
This expansion assumes that the auxin field varies over many cells, so that its $x$-derivatives
stay $\mathcal O(1)$ as $
\epsilon \to 0$. For a Fourier mode with tissue wavenumber $k$, this requires $\epsilon k\ll 1$. When $D(a^{(0)})$ is positive and bounded away from zero, this long-wave approximation is regular. If $D(a^{(0)})<0$, however, the leading-order equation is backward parabolic: the linear growth rate $-D(a^{(0)})k^2$ for wavenumber $k$ is unbounded as $|k|\to\infty$, and the forced correction cannot regularise the evolution of $a^{(0)}$. The discrete model has no such instability, since its wavenumbers
satisfy $|k| \leq \pi/\epsilon$ and its growth rates are bounded. The breakdown instead signals that the ordering of the asymptotic expansion fails in exactly the regime where patterns form, and two cases must be distinguished.

Close to onset, $D(a^{(0)}) \approx D(\bar a)$ is small everywhere, so the leading-order diffusion and higher-order correction terms in $\mathcal{K}$ become comparable. They must be retained together in a distinguished expansion, which we derive next. Farther from onset, the lattice wavenumber $\epsilon k$ of the growing modes becomes $\mathcal{O}(1)$, so the emerging pattern lies outside the regime $\epsilon k\ll 1$ in which a continuum equation can be asymptotically consistent. In that case the discrete model is the appropriate framework, which we return to in \cref{cell_scale_spike}. Despite this, in \cref{reconstituted_PDE} we present a PDE that lacks formal justification but also demonstrates good numerical agreement with the discrete-scale dynamics in this regime.

\subsection{A distinguished continuum limit for weak pattern formation}
\label{sec:weak_pattern_continuum}
\subsubsection{Distinguished scaling and reduced equation}
\label{sec:weak_pattern_derivation}

To describe the first nonlinear growth of the pattern, we examine the distinguished limit in which weak destabilisation and lattice regularisation contribute at the same order. We quantify the distance from onset by
\begin{equation}
    \xi \coloneqq \frac{\Pe}{\Pe_{\mathrm{crit},\infty}}-1, \qquad 0<\xi\ll1,
    \label{eq:weak_pattern_xi}
\end{equation}
so that $D(\bar a;\Pe)=-\xi$. To choose the scales of the weak pattern, we need its width, its amplitude and the time over which it evolves. The linear analysis of \cref{near_onset} gives the width and the timescale: by \eqref{eq:selected_onset_scales}, with $c_2=\xi$, the selected mode has $k_*^2\sim\xi$ and grows at the rate $\sigma_{\max}\sim\xi^2/(2\epsilon^2)$, so the pattern spans $\mathcal{O}(\xi^{-1/2})$ cells and evolves on a timescale of $\epsilon^2/\xi^2$. The amplitude is set by expanding the nonlinear diffusion; near $\bar a$, we expand
\begin{equation}
    D(a)=-\xi-2\beta  (a-\bar a)+\cdots,\qquad \beta\coloneqq\frac{\kappa}{\bar a(2\bar a+\kappa)}>0.
    \label{eq:D_near_onset}
\end{equation}
Hence, the dependence of $D$ on the concentration competes with its destabilising part $-\xi$ once $a-\bar a=\mathcal{O}(\xi)$.
We therefore write
\begin{equation}
    Y=\sqrt\xi  i=\frac{\sqrt\xi}{\epsilon}  x, \qquad S=\frac{\xi^2}{\epsilon^2}  t, \qquad a_i(t)=\bar a+\xi U(Y,S)+\mathcal{O}(\xi^2).
    \label{eq:weak_pattern_scalings}
\end{equation}
The new continuum scale $Y$ is defined over $0 \leq Y < L_Y$ where $L_Y = N \sqrt{\xi}$ and conservation of auxin becomes $\int_0^{L_Y} UdY = 0$. The variables are scaled so that the pattern's width, timescale and amplitude are all $\mathcal{O}(1)$ in $Y$, $S$ and $U$ as $\xi\to0$. The natural scaling near onset is $\xi=\mathcal{O}(\epsilon^2)$, since the first admissible mode becomes unstable at $\xi_c=2\pi^2\epsilon^2$, so we make this particular choice of scaling later in \cref{sec:weak_pattern_bifurcation}. Nevertheless, the derivation below requires only $\xi \ll 1$, corresponding to a weak, many-cell pattern.

We now repeat the discrete multiple-scales calculations of \cref{sec:utg_dms_derivation} in these variables, writing $\eta=\sqrt{\xi}$ and retaining $i$ as the short-scale variable. Three contributions to the flux enter at the same order. Since $a-\bar a=\eta^2U$ and a one-cell shift changes $Y$ by $\eta$, neighbouring concentrations differ by only $\mathcal{O}(\eta^3)$. The diffusive and PIN-mediated fluxes between neighbours have opposite signs, so that their sum is proportional to the effective diffusivity, which is also small near onset: by \eqref{eq:D_near_onset}, $D=-\eta^2(1+2\beta U)+\cdots$. Acting on these differences, $D$ gives a linear and a nonlinear flux, both $\mathcal{O}(\eta^5)$. The third contribution, the leading-order lattice correction $\eta^3 a_{YYY}=\eta^5 U_{YYY}+\cdots$, is of the same order, giving the flux
\begin{equation}
    J_i = \eta^5 \left[ U_Y+2\beta U U_Y+\frac12 U_{YYY} \right] + \mathcal{O}(\eta^6).
    \label{eq:weak_pattern_flux}
\end{equation}
The intermediate PIN expansions and the next flux correction are given in \cref{app:weak_pattern_details}. We substitute \eqref{eq:weak_pattern_flux} into the discrete conservation law. Since neighbouring fluxes are evaluated $\eta$ apart in $Y$, their difference introduces one further factor of $\eta$, matching $\epsilon^2a_t=\eta^6U_S+\mathcal{O}(\eta^8)$ under the chosen time scaling. Equating the $\mathcal{O}(\eta^6)$ terms yields the weak-pattern equation
\begin{equation}
    U_S = \partial_{YY} \left[ -U - \beta U^2 - \frac12 U_{YY} \right].
\label{eq:weak_pattern_pde}
\end{equation}
This reduced equation gives a simple interpretation of the near-onset patterning mechanism. The linear term $-U$ represents the weak reverse-diffusive effect that appears when up-the-gradient transport just exceeds passive smoothing, causing long spatial variations to grow. The nonlinear term $-\beta U^2$ reflects the dependence of the effective diffusivity on auxin concentration and reinforces this aggregation as the pattern develops. Finally, the term $-\tfrac12 U_{YY}$ produces a fourth-order contribution $-\tfrac12 U_{YYYY}$ to the evolution. This leading-order effect of the finite cell length damps short wavelengths and selects a finite pattern scale.

Finite-speed PIN relaxation enters only through the terms $\Theta a_{xt}$ and $\Xi a_xa_t$ of \eqref{eq:utg_dms_a2}, which each contain a time derivative. Since $\epsilon^2\partial_t=\eta^4\partial_S$, they contribute at $\mathcal{O}(\eta^7)$ and $\mathcal{O}(\eta^9)$ to the flux, beyond its leading-order $\mathcal{O}(\eta^5)$ terms. The PIN populations are therefore given solely by the auxin at leading order as a consequence of the distinguished slow time, rather than through an imposed quasi-steady-state approximation. \Cref{sec:qssa_validity} compares the full model with its QSSA reduction far above onset.

Before using \eqref{eq:weak_pattern_pde} to analyse the nonlinear growth of the pattern in \cref{sec:weak_pattern_bifurcation}, we check that it reproduces the linear predictions of \cref{near_onset}. Linearisation about $U = 0$ gives the growth rate of linear perturbations as
\begin{equation}
    \sigma(q)=q^2-\frac12q^4 =q^2\left(1-\frac{q^2}{2}\right).
\label{eq:weak_pattern_dispersion}
\end{equation}
Unlike the backward-parabolic equation \eqref{eq:utg_dms_a0}, equation \eqref{eq:weak_pattern_pde} therefore has a bounded unstable band of modes and damps high wavenumbers, and it is locally well-posed for sufficiently smooth initial data. Periodicity restricts the wavenumbers to multiples of $2\pi/L_Y$, and the zero-mean constraint removes $q=0$, so the first admissible mode is $q_1=2\pi/L_Y=2\pi/(N\sqrt\xi)$. By \eqref{eq:weak_pattern_dispersion}, this mode grows only if $q_1<\sqrt2$, that is, if $\xi>2\pi^2/N^2$. The finite-domain threshold is therefore
\begin{equation}
\xi_c=2\pi^2\epsilon^2,\qquad
\Pe  _{\mathrm{crit},N}
=\Pe  _{\mathrm{crit},\infty}(1+2\pi^2\epsilon^2)+\mathcal{O}(\epsilon^4),
\label{eq:weak_pattern_finite_threshold}
\end{equation}
agreeing with the expansion of \eqref{eq:finite_discrete_threshold}.
When $L_Y\gg1$, maximising $\sigma(q)$ over continuous $q$ gives $q_*=1$, so the peaks are $\ell_*\sim2\pi/\sqrt\xi$ cells apart, and the selected mode grows at the rate $\sigma_{\max}\sim\xi^2/(2\epsilon^2)$ in the diffusive time $t$, recovering \eqref{eq:selected_onset_scales}.

\subsubsection{Subcritical bifurcation near onset}
\label{sec:weak_pattern_bifurcation}

The linear analysis determines when the homogeneous state loses stability, but not the subsequent dynamics. If the bifurcation were supercritical, the pattern just above onset would saturate at an amplitude that vanishes as $\xi\to0$. Simulations suggest otherwise: close to onset, the pattern grows into large spikes, as shown in \cref{fig:dynamics_kymograph}(c,f), and in the forward sweep of \cref{fig:subcritical_bifurcation} the amplitude jumps from $A = \bar a = 1$ to $A\approx35$ around $\Pe  _{\mathrm{crit}}$. To examine whether or not the bifurcation is indeed subcritical, we carry out a weakly nonlinear analysis of \eqref{eq:weak_pattern_pde}. We arrive at the appropriate amplitude equation by first adopting the scalings $\xi=\epsilon^2\theta$, $Y=\sqrt\theta  x$, $S=\theta^2T$ and $U=W/\theta$. Here, $\theta$ is the rescaled distance from onset, so that $D(\bar a)=-\epsilon^2\theta$, while the tissue coordinate $x=\epsilon i$, the slow time $T=\epsilon^2t$ and $W$ are the rescaled space, time and auxin perturbation, respectively. All four are $\mathcal{O}(1)$ as $\epsilon\to0$. This rescaling maps the domain $0\le Y<L_Y=\sqrt\theta$ onto $0\le x<1$ and gives $a-\bar a=\epsilon^2W$ and
\begin{equation}
    W_T = \partial_{xx} \left[ -\theta W-\beta W^2-\frac12 W_{xx} \right], \qquad \int_0^1 W  dx=0.
\label{eq:weak_pattern_fixed_domain}
\end{equation}
Unlike \eqref{eq:weak_pattern_pde}, equation \eqref{eq:weak_pattern_fixed_domain} is defined on a fixed domain, and the rescaled distance from onset $\theta$ appears in the equation itself, as the coefficient of the destabilising term. The lowest admissible linear wavenumber $k_c=2\pi$ is neutrally stable at $\theta_c=k_c^2/2=2\pi^2$. For $\rho$ small, we introduce the detuning $\theta=\theta_c+\rho^2\theta_2$ and the slow time $\tau=\rho^2T$. Expanding $W$ in powers of $\rho$ yields the leading-order field $W=\rho(Ce^{\iota k_cx}+\overline C e^{-\iota k_cx})+\mathcal{O}(\rho^2)$; the corresponding solvability condition at $\mathcal{O}(\rho^3)$ specifies the evolution of $C$ as
\begin{equation}
    \frac{dC}{d\tau} = \theta_2k_c^2C + \frac{4\beta^2}{3}|C|^2C.
\label{eq:landau_weak_pattern}
\end{equation}
The details of this calculation are given in \cref{app:landau_details}. Writing $r=|C|$, the non-zero equilibrium satisfies $r_*^2 = -\frac{3\theta_2k_c^2}{4\beta^2}$, so it exists only for $\theta_2 < 0$, on the linearly stable side of onset, and is itself unstable. Hence, the bifurcation is subcritical.

This subcriticality explains why, just past onset, the simulations jump directly to large-amplitude spikes rather than forming small-amplitude patterns: the small-amplitude patterned branch lies below the threshold and is unstable, so a growing perturbation has no nearby stable weak pattern to settle on. It also suggests the possibility that patterned states exist below the threshold for linear stability, where they coexist with the stable homogeneous state. The weakly nonlinear calculation does not, however, establish that this unstable branch connects to the stable large-amplitude spikes, nor does it determine their fold. These questions require the discrete cell-scale analysis of \cref{cell_scale_spike}.

\subsubsection{Validity and numerical verification}
\label{sec:weak_pattern_validity_num_sol}

The weak-pattern equation \eqref{eq:weak_pattern_pde} provides a controlled continuum description close to onset, before the emerging peaks become tied to the cellular lattice. It requires $0<\xi\ll1$, with $U$ and its relevant $Y$-derivatives remaining $\mathcal{O}(1)$, that is, $a-\bar a=\mathcal{O}(\xi)$ and a pattern width of $\mathcal{O}(\xi^{-1/2})\gg1$ cells. It is therefore expected to break down as the peaks grow and sharpen to the cell scale. Since this depends on the evolving solution, there is no universal stopping time for the continuum description, so we compare the two models at a fixed rescaled time.

\begin{figure}[h!]
    \centering
    \includegraphics[width=\textwidth]{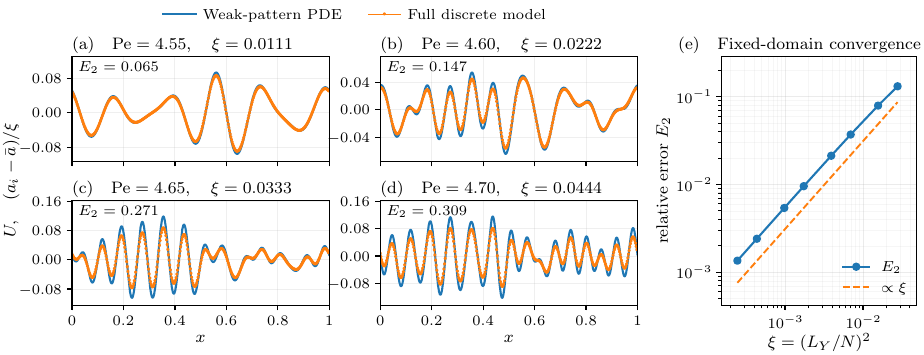}%
    \caption{\textbf{Continuum equation for the weak-pattern state.} Near onset, the weak-pattern equation \eqref{eq:weak_pattern_pde} reproduces the discrete dynamics of \eqref{model_nd}, with an error proportional to the distance from onset, $\xi$ of \eqref{eq:weak_pattern_xi}. Here, $(\gamma,\delta,\bar a)=(1,1,1)$, so $\Pe_{\mathrm{crit},\infty}=4.5$ from \eqref{eq:Pe-crit-analytical}, and all comparisons are at the rescaled time $S_f=\xi^2t_f/\epsilon^2=5$. \textbf{(a--d)} Profiles of the scaled auxin perturbation $U$ of \eqref{eq:weak_pattern_scalings} from the weak-pattern PDE (blue curves) and the full discrete model (orange markers), with $N=400$ and the indicated P\'eclet numbers. As $\xi$ increases, the pattern develops more, narrower peaks, and the PDE overestimates the peaks. \textbf{(e)} Convergence on a fixed, rescaled domain $L_Y=20$, with $\xi_N$ and $\Pe_N$ and the error $E_2$ defined in \cref{sec:weak_pattern_validity_num_sol}.}
    \label{fig:weak_pattern_convergence}
\end{figure}

\Cref{fig:weak_pattern_convergence} compares \eqref{eq:weak_pattern_pde} with the full discrete model at the same rescaled time, late enough that the nonlinear terms in \eqref{eq:weak_pattern_pde} have an impact on the dynamics, but before the peaks sharpen. We choose $S_f=5$, or $t_f=\epsilon^2S_f/\xi^2$. We define the relative discrepancy as
\begin{equation}
    E_2 \coloneqq \frac{ \left\| \boldsymbol U^{\mathrm{disc}} - \boldsymbol U^{\mathrm{PDE}} \right\|_2 }{ \left\| \boldsymbol U^{\mathrm{PDE}} \right\|_2 },
\label{eq:weak_pattern_numerical_error}
\end{equation}
where $\boldsymbol U^{\mathrm{disc}}$ and $\boldsymbol U^{\mathrm{PDE}}$ have components $U_i^{\mathrm{disc}}=(a_i(t_f)-\bar a)/\xi$ and $U_i^{\mathrm{PDE}} = U(Y_i,S_f)$ for $i=1,\dots,N$, with $Y_i=\sqrt{\xi}  i$. With $N=400$, \cref{fig:weak_pattern_convergence}(a--d) shows that the agreement is best closest to onset and deteriorates as $\xi$ increases, linearly with $\xi$. Moving away from onset at fixed $N$ changes both $\xi$ and the rescaled domain length $L_Y = N\sqrt{\xi}$. To isolate the truncation error, the fixed-domain test in \cref{fig:weak_pattern_convergence}(e) uses $L_Y = 20$ and increases $N$, with
\begin{equation}
    \xi_N=\left(\frac{L_Y}{N}\right)^2,\qquad \Pe  _N = \Pe  _{\mathrm{crit},\infty}(1+\xi_N),
\label{eq:weak_pattern_convergence_sequence}
\end{equation}
so that $\xi_N \to 0$ along the distinguished limit. With a fixed smooth initial condition, the error decreases proportionally to $\xi$, matching the predicted $\mathcal{O}(\xi)$ truncation error.

These comparisons support the validity of the continuum approximation while the auxin perturbation remains weak and spans many cells. As the auxin peaks grow and narrow, they leave this regime. The resulting spikes and their slow coarsening therefore require a description that resolves individual cells, which we develop next.

\section{Cell-scale spikes and slow coarsening}
\label{cell_scale_spike}

\Cref{sec:continuous_model} described pattern formation while patterns vary over many cells. The simulations of \cref{fig:dynamics_kymograph} show that this stage is short-lived: the peaks quickly sharpen into \emph{strong spikes}, whose amplitude greatly exceeds the mean auxin level and whose cores occupy only a few cells. These spikes then interact over a much longer timescale. The continuum equations cannot follow either stage, because the cell length is no longer small compared with the width of a spike. The subcritical bifurcation identified in \cref{sec:weak_pattern_bifurcation} also left open the possibility for patterning below the threshold for linear instability. We therefore return to the discrete model with three aims: to find the large-amplitude branch and its range of existence (\cref{sec:strong_spike_overview}), to approximate the shape of the spikes on this branch (\cref{large_amplitude_spikes}), and to explain their emergent, slow coarsening dynamics (\cref{sec:spike_coarsening}).

\subsection{Bifurcation structure of the strong-spike regime}
\label{sec:strong_spike_overview}

\begin{figure}[h!]
\centering
\includegraphics[width=\linewidth]{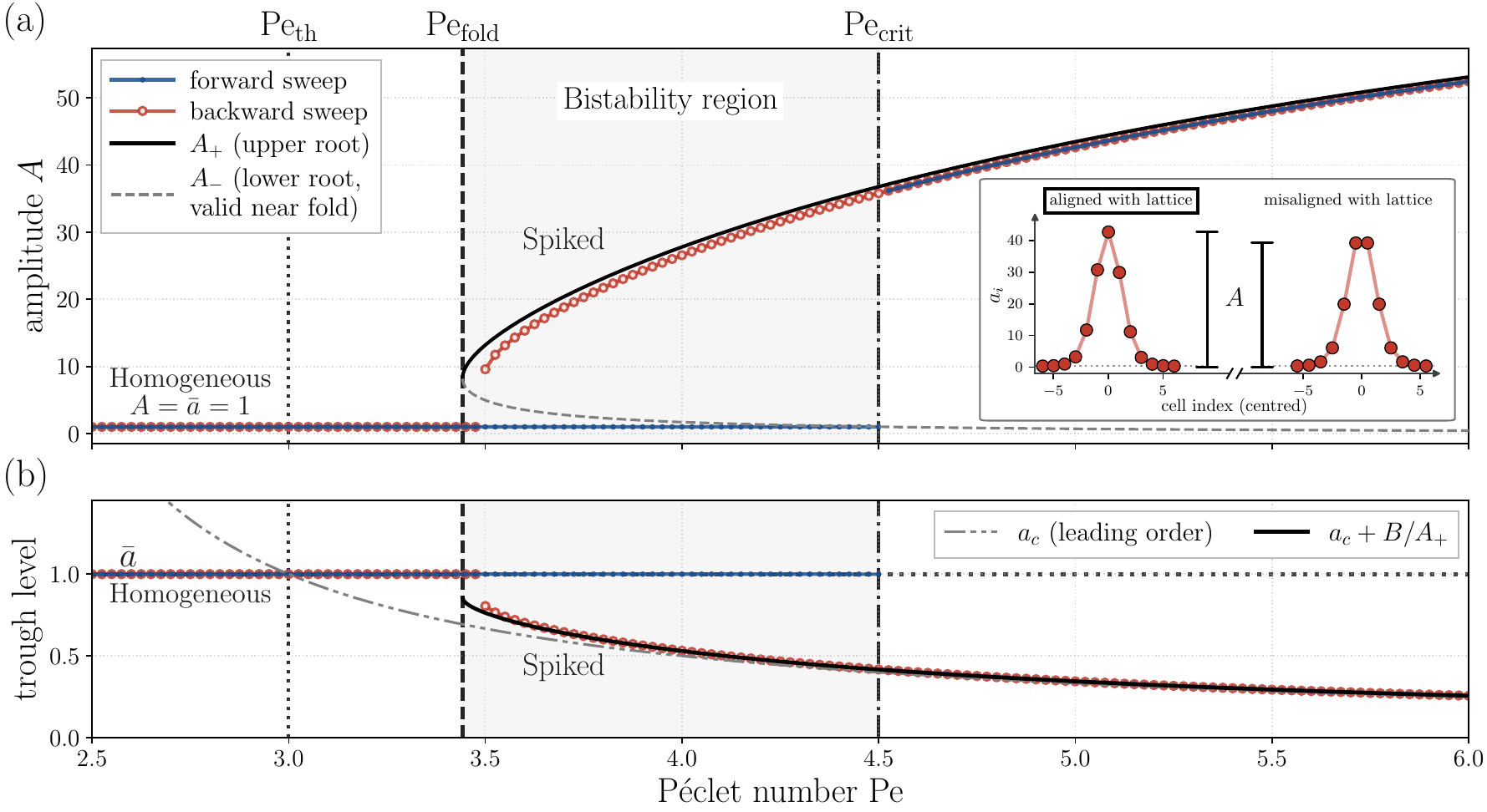}%
\caption{\textbf{Strong-spike branch and hysteresis.} The single-spike branch of the discrete model \eqref{model_nd}, labelled ``Spiked'', extends below the linear threshold to a fold, so homogeneous and spiked states coexist in a bistable region. Parameters are $(\gamma,\delta,\bar a)=(1,1,1)$ and $N=201$. \textbf{(a) Spike amplitude} $A=\max_i a_i$, with roots $A_\pm$ of \eqref{eq:amplitude_quadratic}; $A_-$ is valid only near the fold. \textbf{(b) Trough level} $\min_i a_i$, the auxin concentration in the depleted region around a spike, with its leading-order value $a_c$ and the first correction $a_c+B/A_+$ from \eqref{eq:trough_composite}. In the forward sweep (blue dots), small perturbations about the homogeneous state are used until onset, then converged states initialise successive parameter steps. The backward sweep (red circles) continues the spiked state to its collapse. Vertical lines mark $\Pe_{\mathrm{th}}=2+\kappa/\bar a$, $\Pe_{\mathrm{fold}}$ from \eqref{eq:fold_condition} and $\Pe_{\mathrm{crit}}$ from \eqref{eq:Pe-crit-analytical}. Shading indicates bistability. \textbf{Inset:} at the same $\Pe$, a spike centred on a cell (aligned, analysed here) is taller than one centred between two cells (misaligned).}
\label{fig:subcritical_bifurcation}
\end{figure}

To probe the existence of the large-amplitude branch of patterns, we numerically continue patterned states. We step $\Pe$ across $[2.5,6]$ in increments of $0.025$ and, at each value, numerically integrate the discrete model \eqref{model_nd} in time to a steady state, which then serves as the initial condition at the next value. Since time integration converges only to stable states, this procedure follows the stable branches but not the unstable branch that meets the spike branch at the fold. \Cref{fig:subcritical_bifurcation} shows forward (increasing $\Pe $) and backward (decreasing $\Pe $) parameter sweeps. In the forward sweep, the homogeneous state is perturbed by a small, spatially random disturbance and remains stable until the linear instability threshold $\Pe  _{\mathrm{crit}}$ derived in \cref{near_onset}. Beyond this point, a large-amplitude patterned state develops, as expected from the subcritical bifurcation found in \cref{sec:weak_pattern_bifurcation}. The backward sweep then continues the large-amplitude single-spike state, like those reached by coarsening in \cref{fig:dynamics_kymograph}(c,f), towards smaller $\Pe$, revealing that this patterned branch persists well below $\Pe_{\mathrm{crit}}$ before terminating in a fold bifurcation.

Figure \ref{fig:subcritical_bifurcation} therefore supplies the large-amplitude counterpart to the weakly nonlinear analysis of \cref{sec:weak_pattern_bifurcation}: a stable single-spike branch that persists below onset and is lost at a fold. Besides the linear threshold $\Pe  _{\mathrm{crit}}$, two values organise the strong-spike branch: $\Pe  _{\mathrm{fold}}$, where the large-amplitude branch terminates, and its large-domain limit $\Pe  _{\mathrm{th}}$, where the concentration around a large spike rises to the mean auxin level. For the branch studied here, the asymptotic results of \cref{large_amplitude_spikes} and the numerical sweeps together give
\begin{equation}
    \Pe_{\mathrm{th}} \leq \Pe_{\mathrm{fold}} \leq \Pe_{\mathrm{crit}}.
\label{eq:threshold_ordering}
\end{equation}
For $\Pe  < \Pe  _{\mathrm{fold}}$, the auxin profile relaxes to the homogeneous solution. Between $\Pe  _{\mathrm{fold}}$ and $\Pe  _{\mathrm{crit}}$, stable homogeneous and single-spike states coexist, and which one is reached depends on the initial condition and the history, as the hysteresis between the two sweeps shows. Finally, above $\Pe  _{\mathrm{crit}}$, the homogeneous state is unstable and, in general, small perturbations develop into patterned states. Biologically, this bistability gives the pattern an effective memory: once an auxin maximum is formed, it can survive a decrease in transport.

\subsection{Discrete structure of a strong spike}
\label{large_amplitude_spikes}
Here, we study the dynamics beyond the regime of validity of \cref{sec:continuous_model}, in the so-called \emph{strong-spike} regime where large, narrow spikes form that are fundamentally discrete. Retaining the discrete cell index explicitly, we seek a large-amplitude localised solution for the spike core, matched to a broad, nearly uniform state that we refer to as a \emph{trough}. Since we have observed established spikes changing only slowly (\cref{fig:dynamics_kymograph}), we first derive their structure at steady state, where the PIN equations can be solved exactly, and later establish how early in the dynamics the steady-state structure begins to form.

Setting $\dot p^\pm_i=0$ in the discrete system of equations gives
\begin{equation}
    p_i^+ = \frac{\gamma a_{i+1}}{Z_i}, \qquad p_i^- = \frac{\gamma a_{i-1}}{Z_i}, \qquad Z_i \coloneqq \delta+\gamma(a_{i-1}+a_{i+1}).
\label{eq:steady_pin}
\end{equation}
Each cell therefore splits its membrane PIN between its two faces in proportion to the auxin concentration in the neighbouring cells they face. At steady state, the conservative auxin equation implies that the flux is independent of $i$, so $J_i\equiv J$. Writing the discrete auxin flux \eqref{eq:utg_dms_flux_pm} as $J_i=a_i-a_{i+1}+\Pe(p_i^+a_i-p_{i+1}^-a_{i+1})$ and substituting \eqref{eq:steady_pin} gives
\begin{equation}
    J_i = a_i a_{i+1} \left( H_{i+1}-H_i \right), \qquad H_i \coloneqq \frac{1}{a_i} - \frac{\Pe  \gamma}{Z_i}.
\label{eq:flux_potential}
\end{equation}
This form expresses the flux through differences of a single cell quantity $H_i$, which acts as a potential: auxin flows from cell $i$ to cell $i+1$ when $H_{i+1} > H_i$. For positive concentrations, periodicity implies
\begin{equation}
0=\sum_{i=1}^N(H_{i+1}-H_i)=J\sum_{i=1}^N\frac{1}{a_i a_{i+1}},
\end{equation}
so $J=0$ and every steady state satisfies the discrete invariant $H_i\equiv C$, for some constant $C$. This reduces the steady problem to an algebraic relation between neighbouring cells, which we now solve in the spike core and in the trough.

\subsubsection{Spike profile}
\label{spike_profile}
In the numerical simulations of \cref{fig:dynamics_kymograph}, each spike occupies only a few cells. We therefore consider a large spike centred at cell $i_\star$, and introduce the inner spike coordinate $j=i-i_\star$. We assume that the spike core occupies $\mathcal O (1)$ cells and write
\begin{equation}
    a_{i_\star+j} = A U_j, \qquad A\coloneqq a_{i_\star}\gg1, \qquad U_0=1.
\label{eq:spike_inner_scaling}
\end{equation}
The surrounding trough remains $\mathcal{O}(1)$ and extends over $\mathcal{O}(N)$ cells. In the core, both terms of $H_i$ \eqref{eq:flux_potential} are $\mathcal{O}(A^{-1})$, so we set $C = C_1/A + \mathcal{O}(A^{-2})$. Substituting \eqref{eq:spike_inner_scaling} into $H_i\equiv C$ gives, at leading order,
\begin{equation}
    \frac{1}{U_j} - \frac{\Pe  }{U_{j-1}+U_{j+1}} = C_1.
\label{eq:inner_spike}
\end{equation}
The constant $C_1$ is determined as part of this inner problem. Requiring reflection symmetry about the peak, $U_j=U_{-j}$, together with $U_0=1$ and $U_j\to0$ as $|j|\to\infty$, gives the closed-form solution
\begin{equation}
    U_j = \frac{\Pe  +2} {\lambda^j+\lambda^{-j}+\Pe  }, \qquad \lambda = \frac{1}{2} \left( \Pe  -\sqrt{\Pe  ^2-4} \right), \qquad C_1 = -\frac{(\Pe  -2)(\Pe  +1)}{\Pe  +2},
\label{eq:spike_profile}
\end{equation}
for $\Pe  >2$ (see \cref{app:inner-equation} for details). The spike shape is therefore a function of the parameter $\Pe  $ only, with higher $\Pe  $ yielding sharper spikes. The profile decays geometrically as $U_j\sim(\Pe  +2)\lambda^{|j|}$ for $|j|\gg1$, noting $0 < \lambda < 1$ since $\Pe > 2$. Therefore, the spike width remains $\mathcal{O}(1)$ cells as $N$ increases. In the tissue coordinate $x=i/N$, the same core has width $\mathcal{O}(\epsilon)$ and therefore collapses to zero width as $\epsilon\to0$. Its internal structure is consequently tied to the cellular lattice and cannot be resolved by the continuum description of \cref{sec:continuous_model}. The analytical profile given here agrees closely with direct steady-state simulations for various values of $\Pe  $, as shown in \cref{fig:well_separated_spike}(a). Biologically, the spike shape is determined only by the ratio of PIN-mediated transport to diffusion, independent of the number of cells in the tissue.

\subsubsection{Trough concentration}

The profile \eqref{eq:spike_profile} is normalised by the unknown amplitude $A$. To determine $A$, we first find the concentration in the trough and then impose conservation of total auxin. Away from the spike, in the trough, the auxin concentration is approximately uniform, say $a_{\mathrm{trough}}$. In a uniform state $a_i\equiv a$, we have $Z_i=\delta+2\gamma a$, so $H_i=H(a)$ with $H(a)\coloneqq1/a-\Pe\gamma/(\delta+2\gamma a)$. Since $H_i$ takes the same value $C=C_1/A$ throughout, matching in this uniform outer region gives
\begin{equation}
    \label{eq:H_outer}
    H(a_{\mathrm{trough}})=\frac{C_1}{A}+\mathcal{O}(A^{-2}).
\end{equation}
To find $a_{\mathrm{trough}}$, we pose an expansion in inverse powers of $A$. At leading order the matching condition \eqref{eq:H_outer} gives $H(a_c)=0$, and at $\mathcal{O}(A^{-1})$ it gives $H'(a_c)B=C_1$, so that
\begin{equation}
    a_{\mathrm{trough}}=a_c+\frac BA+\mathcal{O}(A^{-2}), \qquad \text{with} \qquad a_c  = \frac{\kappa}{\Pe  -2}, \quad \text{and}\quad B=a_c^2\frac{\Pe  (\Pe  +1)}{\Pe  +2}.
    \label{eq:trough_composite}
\end{equation}
The leading-order term, $a_c$, decreases monotonically as $\Pe  $ increases, so stronger PIN-mediated transport produces an increasingly depleted background around the spike. This depleted zone is the counterpart of the auxin-depleted region around young primordia at the shoot apex, which prevents new primordia from forming nearby \cite{reinhardt2003regulation,smith2006plausible}. Physically, the trough settles where PIN-mediated efflux through each membrane face, $\Pe  p^\pm a$, balances passive efflux, $a$. A higher trough would drain into the spike, and a lower one would be refilled from it. The constant $2$ in $a_c=\kappa/(\Pe  -2)$ reflects the two membrane faces competing for the common intracellular PIN pool. The first correction $B/A$ matters most near the fold bifurcation, where $A$ is smallest, and substantially improves the trough prediction in \cref{fig:subcritical_bifurcation}.

\subsubsection{Spike amplitude and fold bifurcation}
To determine the spike amplitude $A$ plotted in \cref{fig:subcritical_bifurcation}(a) and where this spiked branch ends, we combine the local spike structure with conservation of total auxin. Let $\mathcal S\coloneqq\sum_{j=-\infty}^{\infty}U_j$ be the area of the normalised spike core. \Cref{app_S_evaluation} gives $\mathcal S = 2\sqrt{(\Pe  +2) / (\Pe  -2)}$. Combining our inner and outer expansions, i.e. solutions in the spike core and in the trough, we write the auxin profile as $a_{i_\star+j}\simeq a_{\mathrm{trough}}+(A-a_{\mathrm{trough}})U_j$. Summing and imposing mass conservation gives
\begin{equation}
    \bar a = a_{\mathrm{trough}} + \frac{\mathcal S}{N} \left(A-a_{\mathrm{trough}} \right).
\label{eq:single_spike_mass}
\end{equation}
By \eqref{eq:single_spike_mass}, the auxin held in the spike above the trough level must come from depleting the trough below the mean, so a spike can exist only if $a_{\text{trough}} < \bar a$. Substituting \eqref{eq:trough_composite} into \eqref{eq:single_spike_mass} and multiplying by $A$ gives, to the retained order, an equation for the amplitude of the spike
\begin{equation}
    \frac{\mathcal S}{N}A^2 - \left[ \bar a - \left( 1-\frac{\mathcal S}{N} \right)a_c \right]A + \left( 1-\frac{\mathcal S}{N} \right)B = 0.
\label{eq:amplitude_quadratic}
\end{equation}
Its large upper root $A_+$ follows the numerically stable branch in Figure \ref{fig:subcritical_bifurcation}. Away from the fold bifurcation, $A_+\sim N(\bar a-a_c)/\mathcal S$, so the amplitude is proportional to the number of cells. A spike collects the auxin drained from the whole file, so a maximum fed by more cells is stronger. The lower root $A_-$ approximates the unstable branch that meets the spiked branch at the fold, and is meaningful only while both roots remain large, since \eqref{eq:amplitude_quadratic} assumes $A \gg 1$. Explicit roots and the discriminant calculation are given in \cref{app:fold_details}.

\begin{figure}[!ht]
\centering
\includegraphics[width=\linewidth]{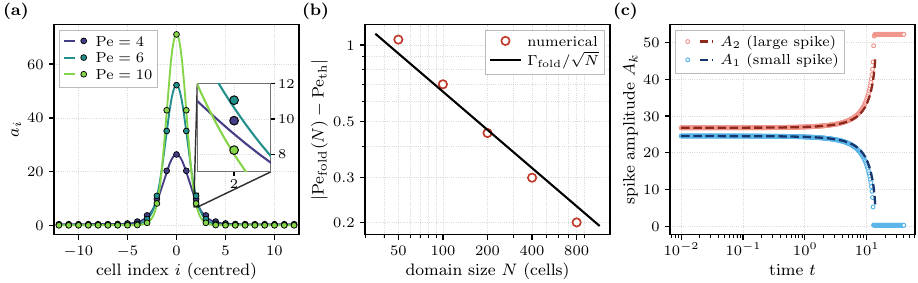}%
\caption{\textbf{Tests of the discrete spike reduction}, for $(\gamma,\delta,\bar a)=(1,1,1)$. \textbf{(a)} Steady single spikes for $N=200$: simulation (markers) and $a_c+(A-a_c)U_j$, with $U_j$ from \eqref{eq:spike_profile} (lines). Our asymptotic spike profile matches the shape of the discrete-model spike. \textbf{(b)} Fold shift $\Pe_{\mathrm{fold}}-\Pe_{\mathrm{th}}$ against $N$: simulations lowering $\Pe$ in steps of $0.05$ until the spike collapses (markers) and \eqref{eq:fold_shift} (line). The shift decays like $N^{-1/2}$, as predicted. \textbf{(c)} Two competing spikes at $\Pe=6$ and $N=200$, starting 10\% apart in amplitude: simulation (markers) and the spike-amplitude equations \eqref{eq:amplitude_ode_potential} (dashed). The equations track both amplitudes up to $t=8$ and lose accuracy only as the smaller spike collapses.}
\label{fig:well_separated_spike}
\end{figure}

The fold $\Pe_\text{fold}$, below which no spikes exist, is where the two roots of \eqref{eq:amplitude_quadratic} meet. Since $A$ grows linearly with $N$, the correction $B/A$ to the trough vanishes as $N \to \infty$, and the existence condition $a_{\text{trough}} < \bar a$ reduces to $a_c < \bar a$. The fold therefore approaches $\Pe = \Pe_{\text{th}}$ in the limit, at which the trough level $a_c$ reaches the mean $\bar a$, namely $\Pe_{\text{th}} = 2 + \kappa / \bar a$. Comparing with \eqref{eq:Pe-crit-analytical} shows that, in the same limit, the linear instability threshold is $\Pe_{\text{crit}} = \Pe_{\text{th}}^2/2$. Since $\Pe_{\text{th}}>2$, we have $\Pe_{\text{th}} < \Pe_{\text{crit}}$. Therefore, in large domains, a spike persists at weaker transport than is needed to create one from the homogeneous state, so the bistable window of \cref{fig:subcritical_bifurcation} exists for every choice of parameters, not only for the reference values used. For large but finite $N$, the correction $B/A > 0$ keeps the trough above $a_c$, so that the fold lies above $\Pe_{\text{th}}$. Setting the discriminant of \eqref{eq:amplitude_quadratic} to zero and expanding about $\Pe_\text{th}$ gives
\begin{align}
    \Pe  _{\mathrm{fold}}-\Pe  _{\mathrm{th}} &\sim\frac{\Gamma_{\mathrm{fold}}}{\sqrt N}, \qquad \text{where} \qquad  \Gamma_{\mathrm{fold}} =\frac{2\sqrt{\mathcal S_{\mathrm{th}}B_{\mathrm{th}}}} {|a_c'(\Pe  _{\mathrm{th}})|}. \label{eq:fold_shift}
\end{align}
Here, $\mathcal S_{\mathrm{th}}$ and $B_{\mathrm{th}}$ denote $\mathcal S$ and $B$ evaluated at $\Pe=\Pe_{\mathrm{th}}$. Thus, the fold $\Pe_{\mathrm{fold}}$ approaches $\Pe_{\mathrm{th}}$ from above with an $N^{-1/2}$ correction. The numerical fold locations in \cref{fig:well_separated_spike}(b) closely follow this scaling. Larger domains can therefore sustain a strongly localised pattern at weaker relative active transport.

\subsubsection{Spike structure during coarsening}
The construction above is for a single spike at steady state, whereas the simulations of Figure \ref{fig:dynamics_kymograph}(c,d) contain many spikes that coarsen over time. Since spikes sharpen quickly but coarsen slowly, we assume that each spike core, which spans only a few cells, relaxes to its steady shape much faster than the spikes coarsen. The same asymptotic description may therefore be expected to approximately hold shortly after pattern saturation. To test this, we extend the mass balance \eqref{eq:single_spike_mass} to $m$ approximately identical, well-separated spikes with shared amplitude $A^{(m)}$:
\begin{equation}
    A^{(m)} = a_{\mathrm{trough}} + \frac{ N(\bar a-a_{\mathrm{trough}}) }{ m\mathcal S }, \qquad a_{\mathrm{trough}} = a_c+\frac{B}{A^{(m)}}.
\label{eq:m_spike_mass}
\end{equation}
Thus, once the number of surviving spikes $m$ is specified, the strong-spike asymptotics predict both their typical amplitude and the surrounding trough concentration, assuming near-identical spikes. The factor $1/m$ reflects the fact that spikes share a fixed pool of auxin, so the more spikes there are, the weaker each one is.

\begin{figure}[!ht]
\centering
\includegraphics[width=\linewidth]{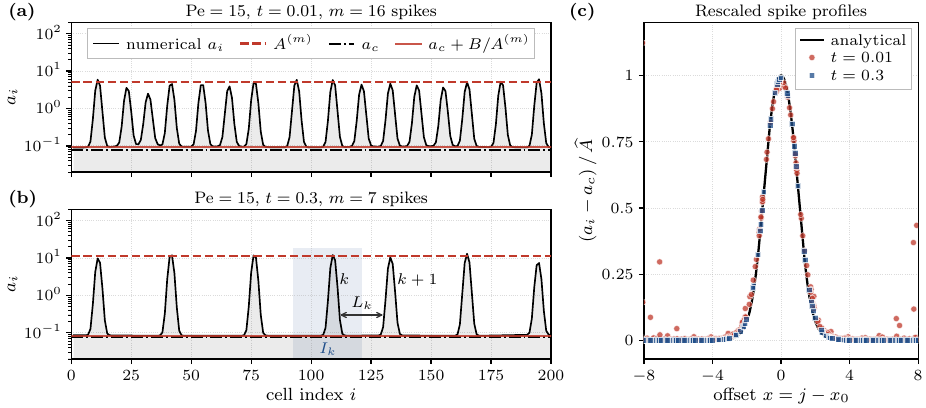}%
\caption{\textbf{Multi-spike predictions during evolution}, at $\Pe=15$, $N=200$ and $(\gamma,\delta,\bar a)=(1,1,1)$. The strong-spike asymptotics of \cref{large_amplitude_spikes} predict amplitude, trough level and spike shape while the pattern is coarsening. \textbf{(a,b)} Profiles at $t=0.01$ and $0.3$, containing $m=16$ and $7$ spikes. Horizontal lines are the predictions of \eqref{eq:m_spike_mass}: amplitude (red dashed), corrected trough (red solid) and leading-order trough (black dash-dotted). The observed count $m$ is the only numerical input. \textbf{(c)} Every spike in (a) and (b), aligned and rescaled, compared with \eqref{eq:spike_profile}, after a least-squares fit of its centre and height over the nine cells nearest its maximum. Red dots and blue squares correspond to (a) and (b); the black curve is \eqref{eq:spike_profile} with $j$ replaced by the continuous offset $x$, demonstrating excellent agreement. Points far from the centre belong to neighbouring spikes.}
\label{fig:multispike_verification}
\end{figure}

\Cref{fig:multispike_verification}(a,b) applies \eqref{eq:m_spike_mass} at two times from the same simulation, first shortly after pattern saturation with $m=16$ spikes and later after several coarsening events with $m=7$. In both cases, the predicted amplitudes and trough levels agree closely with the full discrete profile, even though the system is still evolving, apparently on a very long timescale. \Cref{fig:multispike_verification}(c) tests the local spike shape itself.  After rescaling each numerical spike by its fitted amplitude and aligning its centre with the analytical profile, all detected spikes lie close to the analytical curve of \eqref{eq:spike_profile}. This shows that the local spike shape is established soon after pattern saturation, while the slower coarsening dynamics are still ongoing.

This local construction does not determine how many spikes survive at a given time. Their initial number is inherited from the linear pattern-selection mechanism of \cref{near_onset}, and subsequently changes through slow interactions between the established spikes. We turn to these interactions next.

\subsection{Slow spike interaction and coarsening}
\label{sec:spike_coarsening}

Once the local spike profiles described in \cref{large_amplitude_spikes} have formed, the subsequent evolution appears to be much slower. At the resolution of the kymographs of \cref{fig:dynamics_kymograph}(c,d), the spikes do not move; instead, the spikes coarsen, with smaller spikes shrinking and disappearing while their neighbours grow. Motivated by the apparent simplicity of these dynamics, we therefore seek a reduced description for the spike amplitudes alone.

Consider $m$ well-separated spikes, numbered $k=1,\dots,m$ from left to right, with amplitudes $A_k\gg1$. Trough $k$ lies between spikes $k$ and $k+1$ and spans $L_k \gg 1$ cells. These quantities are marked in \cref{fig:multispike_verification}(b). Between spike-loss events, their centres and separations are treated as fixed. Based on \cref{fig:multispike_verification}, where every spike keeps the profile \eqref{eq:spike_profile} while the pattern coarsens, we assume that each spike retains its leading-order profile. We also assume that PINs remain near their algebraic quasi-steady values; we return to this latter assumption at the end of this section.

Spikes interact through the auxin flux across the troughs between them, which we express using $H_i$ of \eqref{eq:flux_potential}, with $J_i = a_ia_{i+1}(H_{i+1} - H_i)$. By \eqref{eq:H_outer}, a spike of amplitude $A$ fixes $H_i$ in the adjacent trough at $C_1/A$. Since auxin flows towards larger $H_i$, we define the potential of the spike as minus this value,
\begin{equation}
    \mu(A) \coloneqq -\frac{C_1}{A} = \frac{|C_1|}{A}, \qquad |C_1| = \frac{(\Pe -2) (\Pe +1)}{\Pe +2},
\label{eq:spike_potential}
\end{equation}
with $C_1$ given by \eqref{eq:spike_profile}, so that auxin flows from high to low potential. Since $\mu$ decreases with $A$, a larger spike holds a lower potential. The trough concentration is $a_c+\mathcal{O}(A^{-1})$ and its leading-order flux is approximately constant. In trough $k$, of length $L_k$, we have $a_i \approx a_c$, so each of its cells contributes $H_{i+1} - H_i \approx J_k/a^2_c$, while $H_i$ changes from $-\mu(A_k)$ next to spike $k$ to $-\mu(A_{k+1})$ next to spike $k+1$. Summing these contributions across the trough gives
\begin{equation}
    J_k = \frac{\mu(A_k) - \mu(A_{k+1})}{R_k}, \qquad R_k \coloneqq \frac{L_k}{a_c^2},
\label{eq:trough_flux}
\end{equation}
so the trough acts as a conduit with resistance proportional to its length $L_k$. Since $a_c$ falls as $\Pe$ rises, stronger transport also deepens the troughs and so isolates neighbouring maxima from each other.

To turn these fluxes into equations for the amplitudes, we divide the lattice into blocks, one per spike. Block $k$ is the set $I_k$ of cells from the midpoint of trough $k-1$ to the midpoint of trough $k$, so it contains spike $k$ and the halves of the two troughs beside it (shaded in \cref{fig:multispike_verification}(b)). Let $M_k = \sum_{i\in I_k} a_i$ be the auxin in block $I_k$. Its edges lie in troughs $k-1$ and $k$, which carry the fluxes $J_{k-1}$ and $J_k$, so conservation of mass gives
\begin{equation}
    \epsilon^2\frac{dM_k}{dt} = J_{k-1}-J_k.
\label{eq:block_mass_balance}
\end{equation}
To leading order in the spike amplitude, the composite profile of \cref{large_amplitude_spikes} is $a_{i_\star+j} \approx a_c + (A_k - a_c)U_j$. Summing over the cells in block $I_k$, with $|I_k|$ the number of cells in block $I_k$, we obtain $M_k \approx a_c |I_k| + (A_k - a_c) \mathcal{S}$. Since $a_c$, $\mathcal S$ and $|I_k|$ do not change between loss events, we have $dM_k/dt = \mathcal S dA_k/dt$. Thus, with these approximations, \eqref{eq:trough_flux} and \eqref{eq:block_mass_balance} reduce the full $3N$-variable lattice equations to the \emph{spike-amplitude equations}:
\begin{equation}
    \epsilon^2 \mathcal S\frac{dA_k}{dt} = \frac{\mu(A_{k-1}) -\mu(A_k)}{R_{k-1}} - \frac{\mu(A_k)-\mu(A_{k+1})}{R_k},
\label{eq:amplitude_ode_potential}
\end{equation}
which conserve $\sum_k A_k$, as conservation of total auxin
requires. The direction of mass transfer follows directly from the monotonicity of $\mu(A)$. A larger spike holds a lower potential than a smaller neighbour, so auxin flows down the potential difference into the larger spike. Small amplitude differences are therefore amplified: smaller spikes lose mass while larger spikes gain mass. Biologically, neighbouring maxima compete for auxin, and a small initial advantage decides which one survives.

We can also estimate the timescale on which we expect these spike-coarsening dynamics to occur. Consider an equally spaced array with $A_k=A$ and $L_k=L$, and introduce a small amplitude perturbation $A_k=A+\zeta_k$ with $|\zeta_k|\ll A$. Using $1/A_k = 1/A-\zeta_k/A^2 + \mathcal{O}\!\left( {\zeta_k^2}/{A^3} \right)$, the spike-amplitude equations \eqref{eq:amplitude_ode_potential} linearise to
\begin{equation}
    \epsilon^2\mathcal S\frac{d\zeta_k}{dt} = -\frac{a_c^2|C_1|}{LA^2} \left(\zeta_{k-1} -2\zeta_k +\zeta_{k+1} \right).
\label{eq:coarsening_linearisation}
\end{equation}
Seeking Fourier perturbations of the form $\zeta_k = \widehat\zeta \exp(\sigma_{\text{coarsen}}t+\iota qk)$, with small amplitude $\widehat\zeta$ and wavenumber $q$, gives
\begin{equation}
    \sigma_{\text{coarsen}}(q) = \frac{a_c^2|C_1|}{\epsilon^2\mathcal S L A^2} \left(2-2\cos q \right).
\label{eq:coarsening_dispersion}
\end{equation}
On the periodic array of $m$ spikes, the admissible wavenumbers are $q = 2\pi n/m$ with $n=1,\dots, m-1$; the uniform mode $n = 0$ is excluded because it would change the total auxin.
Every admissible mode has $\sigma_{\text{coarsen}}(q)>0$, so the equal-amplitude configuration is unstable to amplitude differences. The characteristic coarsening time is therefore
\begin{equation}
    t_{\mathrm{coarsen}} = \mathcal O\!\left( \epsilon^2 L A^2 \right).
\label{eq:coarsening_timescale}
\end{equation}
Thus, established spikes interact increasingly slowly as either their separation or their amplitude increases. This explains both the late-time plateaux visible in the kymographs of \cref{fig:dynamics_kymograph} and the slower coarsening observed for strongly developed spikes, for which $A\gg1$.

The system \eqref{eq:amplitude_ode_potential} assumes that all spikes remain large, so it describes the slow competition leading up to each spike-loss event, but not the rapid loss itself. It also does not by itself prove convergence of the full discrete dynamics to a unique single-spike attractor. Nevertheless, excluding mathematically precise edge cases such as exactly symmetric initial conditions, repeated spike losses in our simulations always leave a single surviving spike.

In \cref{fig:well_separated_spike}(c), we compare the spike-amplitude equations \eqref{eq:amplitude_ode_potential} with a direct two-spike simulation, which shows both their accuracy and where they break down. The spike-amplitude equations closely follow the slow growth and decay of the two spikes while both remain in the large-amplitude regime. Once the smaller spike leaves this asymptotic regime, the reduced description loses validity, while the full discrete model follows its rapid collapse.

Finally, given this analysis of spike formation, shape, and coarsening, we query the validity of quasi-steady PIN dynamics. Here, for $\mathcal{O}(1)$ PIN recruitment and removal rates, PIN relaxation occurs on an $\mathcal{O}(\epsilon^2)$ timescale, faster than the $\mathcal{O}(\epsilon^2 LA^2)$ timescale of coarsening. Since $LA^2\gg 1$ in the well-separated strong-spike regime, it is asymptotically consistent to assume quasi-steady PIN dynamics in deriving \eqref{eq:amplitude_ode_potential}, with $t_{\mathrm{coarsen}} \gg t_{\mathrm{PIN}}$. The QSSA is therefore exact at steady state, and holds at leading order near onset (\cref{sec:weak_pattern_continuum}) and during slow coarsening. Far above onset, imposing it changes how many spikes first form, and when, but these differences are transient: the spike counts agree long before the pattern coarsens to a single spike (\cref{sec:qssa_validity}).

\section{Summary}
\label{sec:summary}

\begin{figure}[h!]

\centering
\includegraphics[width=\textwidth]{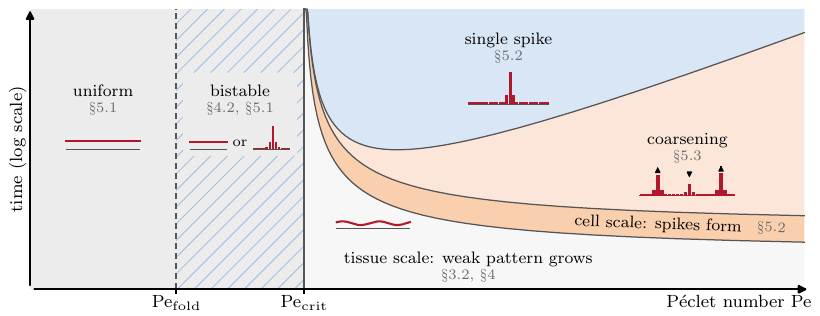}%
\caption{\textbf{Summary of the regimes and stages of up-the-gradient patterning} (schematic, not to scale). Grey section numbers show where each result is derived. For $\Pe<\Pe_{\mathrm{fold}}$, auxin relaxes to the uniform state. Between $\Pe_{\mathrm{fold}}$ and $\Pe_{\mathrm{crit}}$ (hatched), small perturbations of the uniform state decay, but a spike persists once formed. Above $\Pe_{\mathrm{crit}}$, small perturbations develop in stages, separated by the curves. A weak pattern spanning many cells first grows over the time $t_{\mathrm{pattern}}$ of \eqref{eq:t-pattern}. It then sharpens into spikes a few cells wide, and these coarsen on the timescale \eqref{eq:coarsening_timescale} until a single spike remains. The curves diverge as $\Pe$ decreases to $\Pe_\text{crit}$, since $t_\text{pattern} \propto \xi^{-2}$.}
\label{fig:summary_schematic}

\end{figure}

In this study, we asked how up-the-gradient auxin--PIN feedback generates patterns across different spatial and temporal scales and which parts of those dynamics can be represented by a tissue-scale continuum description. We found that no single reduced description is uniformly appropriate throughout the evolution of the pattern. Instead, different stages of pattern formation required different mathematical descriptions, capturing behaviour across different spatial and temporal scales. \Cref{fig:summary_schematic} summarises these stages and the range of $\Pe$ in which each occurs at a fixed number of cells $N$.

In this dynamical system, pattern formation initially develops on a tissue scale spanning many cells. Linearisation of the discrete model determines the instability threshold, the wavelength selected at onset and the associated pattern-formation timescale (\cref{near_onset}). Close to onset, the selected wavelength spans many cells, providing the scale separation required for coarse-graining. The discrete multiple-scales calculation of \cref{sec:utg_dms_derivation} makes this precise: the leading-order equation is a nonlinear diffusion equation whose effective diffusivity changes sign at the same long-wave threshold as the discrete system.

The multiple-scales expansion breaks down when the effective diffusivity becomes negative: the leading-order equation then makes arbitrarily short waves grow arbitrarily fast, so the neglected higher-order terms are no longer small. Rescaling the expansion near onset, so that the weak diffusion and the leading-order lattice correction balance, gives a weak-pattern equation in which the fourth-order term damps short waves (\cref{sec:weak_pattern_continuum}). This equation recovers the finite-domain instability threshold, wavelength and growth-rate scalings of the discrete model and predicts a locally subcritical bifurcation. Thus, the continuum description is most informative during the onset and early nonlinear development of the pattern, while the variation still extends over many cells.

The subsequent nonlinear evolution is fundamentally different. As the peaks sharpen, their cores occupy only $\mathcal{O}(1)$ cells. Cell-to-cell differences are then no longer small and the discrete multiple-scales expansion loses its ordering inside the peak. Returning directly to the lattice in \cref{cell_scale_spike} reveals structure that is not contained in the tissue-scale limit. The strong-spike problem admits a closed-form discrete profile with geometrically decaying tails, and its width remains $\mathcal{O}(1)$ cells as $N$ increases. Matching this core to the broad surrounding trough gives the selected trough concentration, while conservation of total auxin determines the spike amplitude and the finite-domain fold. In large domains, the fold lies below the linear threshold for every choice of parameters, so spikes, once formed, persist when active transport is weakened below the level needed to create them.

A third scale appears after the local spike profiles have formed. Well-separated spikes exchange auxin only weakly through the broad troughs between them, so their amplitudes evolve much more slowly than either the initial pattern-forming instability or the local spike shape. The reduced interaction system we derived explains this coarsening as a competitive mass-transfer process: larger spikes hold a lower potential than their smaller neighbours,
so auxin flows into them at their neighbours’ expense. The resulting amplitude instability gives a coarsening timescale $t_{\mathrm{coarsen}} = \mathcal O\left( \epsilon^2 L A^2 \right)$, which increases with both spike separation and amplitude. The strong separation between pattern formation, local spike relaxation and slow spike interaction therefore emerges from the discrete model itself rather than being imposed as an additional modelling assumption.

These results also clarify the role of PIN timescale separation. In the weak-pattern scaling of \cref{sec:weak_pattern_continuum}, finite-speed PIN-relaxation effects enter beyond the leading-order flux, so the PIN populations take their quasi-steady values \eqref{eq:steady_pin} at leading order without imposing a QSSA in advance. At steady state, the same algebraic PIN relation is exact. Once strong spikes are established, their amplitudes evolve on a timescale much longer than PIN relaxation, making the QSSA asymptotically self-consistent during slow coarsening. Since the spike profile and interaction law depend on the PIN rates only through their ratio $\kappa$, the QSSA captures the leading-order structure of the pattern at every stage. Far above onset, it changes how many spikes first form, and when, but only during a transient (\cref{sec:qssa_validity}).

\section{Discussion}
\label{discussion}

In this first of two studies, we have shown that a continuum description can hold at one stage of pattern formation and fail at the next. Systematic coarse-graining shows when cellular detail can be discarded, and direct analysis of the lattice shows when it becomes essential. The two approaches are therefore complementary. Near onset, a tissue-scale continuum model predicts when patterning begins and at what spacing. The auxin maxima that follow, however, are only a few cells wide, so their shape can only be captured by resolving individual cells. Notably, in large tissues, spikes persist once formed, even if active transport is then weakened below the level needed to create them. The auxin pattern can therefore depend on the history of the tissue, and not only on its current conditions.

Unlike the continuum description, a QSSA for the PIN dynamics preserves the leading-order structure of the pattern at every stage. In the up-the-gradient model, PIN relaxes quickly compared with the auxin dynamics in each regime that we analysed asymptotically. Imposing the QSSA changes how many spikes first form far above onset, and when, but only for a transient that is short compared with the times over which maxima persist (\cref{sec:qssa_validity}). In Part 2, we show that this need not be the case for with-the-flux feedback, where imposing the QSSA can alter the reduced dynamics themselves. This contrast shows that fast PIN dynamics may not, in general, be eliminated on account of their speed alone: the consequences of the QSSA depend strongly on the PIN feedback mechanism. Since several models of auxin transport impose quasi-steady PIN allocation from the outset \cite{bayer2009integration,bilsborough2011model,smith2006plausible}, their predictions of the number and spacing of auxin maxima that first form may be sensitive to this assumption when active transport is strong.

We have focused on deriving asymptotically consistent models through a systematic process of coarse-graining in \cref{sec:continuous_model,cell_scale_spike}. However, relaxing this systematism, we can arrive at a model that appears to provide a useful continuum description of the patterning dynamics, even beyond the regime in which it is asymptotically consistent. In \cref{reconstituted_PDE}, we combine the continuum equations of \cref{sec:utg_dms_derivation} through $\mathcal{O}(\epsilon^2)$ into a single, reconstituted PDE. For $\epsilon k\ll1$, where $k$ is the tissue wavenumber, this PDE is asymptotically consistent: it agrees with the continuum expansion order by order. Its higher derivatives at $\mathcal{O}(\epsilon^2)$ also damp short waves, so it can be evolved numerically past the point where the leading-order nonlinear-diffusion equation becomes backward parabolic. Our exploration in \cref{reconstituted_PDE} establishes, at least numerically, that this reconstituted PDE is able to quantitatively capture the behaviour of the discrete model, even in the strong-spike patterning regime. However, to the best of our knowledge, its validity should be treated with caution: inside a spike core, the highest-order derivatives (derived as an $\mathcal{O}(\epsilon^2)$ correction to the dynamics) are amplified and balance the otherwise leading-order terms. Spike cores therefore lie outside the regime $\epsilon k \ll 1$ in which the PDE is asymptotically
consistent. This apparent breakdown of asymptotic consistency is unresolved here. The reconstituted PDE may still approximate the discrete dynamics well where the asymptotic ordering fails, but we lack a justification for this. Establishing its validity, or refuting it, remains a topic for future exploration.

Our minimal model describes auxin transport in a one-dimensional, periodic file of identical cells, each with a fixed amount of PIN, and conserves total auxin. It thus neglects a range of factors that may be desirable in a more detailed model, such as one intended for quantitative prediction. For instance, adding auxin production and degradation would break the conservation of total auxin, which fixes the spike amplitude in this model. In other reaction–diffusion systems, weak production and degradation can halt coarsening at a finite spacing \cite{brauns2021wavelength}. Resolving the extracellular space between cells could change the passive transport between them, and hence the patterning thresholds. In a file of identical cells, the homogeneous periodic model has no preferred spatial location for a spike. In reality, differences between cells, such as their size or PIN content, may anchor spikes to particular cells.

Here, we have seen that the dynamics vary substantially across different spatial scales. Thus, we expect that systems on evolving domains, such as those associated with growing leaves, pose an interesting avenue for further work. Reaction–diffusion patterning on growing domains has been studied extensively, both for prescribed growth \cite{crampin1999reaction,crampin2002pattern} and for growth that depends on the local concentration \cite{krause2023concentration}. It is natural to couple auxin transport to growth rules in which local auxin maxima promote cell expansion or division. However, our analysis shows that these maxima need not remain tissue-scale objects. If growth responds to cell-scale features of a peak, such as its height or its position relative to cell boundaries, a continuum auxin equation alone may not capture it. Extensions to growing tissues may instead benefit from a hybrid description: continuum transport where the auxin field is smooth, and individual cells where auxin localises. A similar need to resolve individual cells may arise in two- and three-dimensional tissues. There, each cell divides its PIN among several neighbours, so PIN polarity has a direction as well as a magnitude. The shapes of the cells may also influence where auxin localises. In such settings, it would be interesting to determine which additional processes can be coarse-grained systematically, and which remain coupled to the cellular scale.

In summary, through a systematic multiscale analysis of up-the-gradient auxin transport, we have found that no single reduced model describes auxin patterning from its onset to its final state. By combining coarse-graining with direct analysis of the cell lattice, we have seen how the role of the cell scale grows as the pattern develops. At onset it is a small correction, but it then sets the structure, persistence and interactions of auxin maxima. This highlights that whether a continuum reduction is valid depends on the stage of the dynamics, and not only on the original model. Overall, up-the-gradient auxin patterns emerge on the scale of the tissue but are shaped on the scale of the cell.

\appendix
\crefalias{section}{appendix}
\crefalias{subsection}{appendix}
\renewcommand{\theHsection}{\Alph{section}}
\makeatletter
\newcommand{\section@word}{\appendixname~}
\renewcommand{\@seccntformat}[1]{\csname #1@word\endcsname\csname the#1\endcsname\quad}
\makeatother

\section{Details of the discrete and continuum reductions}
\label{app:technical_details}
\subsection{Transformed PIN variables and linear dispersion}
\label{app:linear_stability}

We first rewrite the discrete model in terms of the mean membrane PIN density and the polarity, and then derive the coefficients of the dispersion relation \eqref{eq:cubic-dispersion-summary} and the stability criterion used in \cref{near_onset}. With $\bar p_i=(p_i^++p_i^-)/2$ and $m_i=p_i^+-p_i^-$, \eqref{model_nd} becomes
\begin{equation}
\begin{aligned}
    \epsilon^2 \dot{a}_i &= a_{i-1} - 2 a_i + a_{i+1} + \Pe\Big[ \bar{p}_{i-1}a_{i-1} - 2\bar{p}_i a_i + \bar{p}_{i+1}a_{i+1} + \tfrac{1}{2}\big(m_{i-1}a_{i-1} - m_{i+1}a_{i+1}\big) \Big], \\
    \epsilon^2 \dot{\bar p}_i &= \frac{\gamma}{2} \left(a_{i+1} + a_{i-1}\right) (1- 2\bar{p}_i) - \delta \bar{p}_i, \\
    \epsilon^2 \dot{m}_i &= \gamma \left(a_{i+1} - a_{i-1}\right) (1- 2\bar{p}_i) - \delta m_i, \\
    &p_i + p_i^+ + p_i^- = 1, \qquad i=1,\dots,N, \qquad \text{periodic in } i.
\end{aligned}
\label{nd_system}
\end{equation}
Initial data transform as $\bar p_{i,0}=(p_{i,0}^++p_{i,0}^-)/2$ and $m_{i,0}=p_{i,0}^+-p_{i,0}^-$.

Linearising the transformed system about the homogeneous state with Fourier dependence $\exp(\sigma t+\iota ki)$ gives \eqref{eq:cubic-dispersion-summary}, with
\begin{align}\label{eq:dispersion-coeffs-summary}
    a(k) &= (\delta + 2 \gamma \bar{a}) + \delta + 2(1 - \cos k)\bigl(1 + \tfrac{\Pe    \gamma \bar{a}}{\delta + 2 \gamma \bar{a}}\bigr), \nonumber\\
    b(k) &= (\delta + 2 \gamma \bar{a})\delta + 2(1 - \cos k)\bigl((\delta + 2 \gamma \bar{a}) + \delta + \Pe    \gamma \bar{a}\bigr), \\
    c(k) &= 2(1 - \cos k)  \delta\Bigl((\delta + 2 \gamma \bar{a}) - \tfrac{2\Pe    \gamma^2 \bar{a}^2}{\delta + 2 \gamma \bar{a}}\cos k\Bigr). \nonumber
\end{align}
For a cubic of the form $z^3 + a z^2 + bz + c$, the Routh--Hurwitz criterion gives that all three roots must have negative real part when $a,b,c > 0$ and $ab>c$. Here $z = \epsilon^2\sigma$, and positivity of $a(k)$ and $b(k)$ follows directly from \eqref{eq:dispersion-coeffs-summary}. To verify the remaining inequality, write $ u = \gamma \bar a$, $h = \delta + 2u$ and $q = 2(1-\cos k)$. Since $2u<h$ and $|\cos k| \leq 1$,
\begin{equation}
    c(k) \leq q\delta(h+\Pe   u) = q\left(1+\frac{\Pe   u}{h}\right)b(0) < a(k)b(k),
\end{equation}
where the last inequality uses $b(k)\geq b(0)=\delta h$ and $a(k)>q(1+\Pe  u/h)$. Thus, only $c(k)$ can change the stability of a mode. At $c(k) = 0$, the cubic factors as $z(z^2+a(k)z+b(k))$, so one root is zero while the other two retain negative real parts. For $c(k) < 0$, the cubic has a positive real root. The threshold value $c_4=-1/2$ used in \cref{near_onset} also follows from these coefficients. At $\Pe=\Pe_{\mathrm{crit},\infty}$, given by \eqref{eq:Pe-crit-analytical}, we have $2\Pe\,u^2=h^2$, so $c(k)=\delta hq^2/2$. Since $b(0)=\delta h$, the slow root of \eqref{eq:cubic-dispersion-summary} is $\epsilon^2\sigma_{\rm slow}=-c(k)/b(0)+\mathcal{O}(k^6)=-k^4/2+\mathcal{O}(k^6)$, which gives $c_4=-1/2$ in \eqref{eq:slow-branch-near-onset}.

\subsection{Multiple-scales expansion}
\label{app:dms_details}

To derive the flux \eqref{eq:utg_dms_J1} and the equations \eqref{eq:utg_dms_a0} and \eqref{eq:utg_dms_a2} of \cref{sec:utg_dms_derivation}, we substitute the multiple-scales ansatz into the lattice equations \eqref{eq:utg_dms_flux_pm} and collect powers of $\epsilon$. Using \eqref{eq:utg_dms_two_scales} and Taylor expanding about $x$, we can write the auxin concentration at cells $i\pm1$ as
\begin{equation}
\label{eq:utg_dms_shift}
\begin{aligned}
    a_{i\pm1}(x \pm \epsilon, T_\alpha) = a_{i\pm1} \pm \epsilon\partial_x a_{i\pm1} + \frac{\epsilon^2}{2} \partial_{xx}a_{i\pm1} \pm \frac{\epsilon^3}{6} \partial_{xxx}a_{i\pm1} + \frac{\epsilon^4}{24} \partial_{xxxx}a_{i\pm1} + \mathcal{O}(\epsilon^5),
\end{aligned}
\end{equation}
with analogous expressions for PINs and flux. Arguments on the right-hand side of the equation are $(x,T_\alpha)$. Defining $(\mathcal Dq)_i=q_{i-1}-q_i$ for quantities $q$ and substituting \eqref{eq:utg_dms_expansions} into the conservation law for the auxin gives
\begin{equation}
    \begin{aligned}
    \epsilon^{2-\alpha} \partial_{T_\alpha} \left( a_i^{(0)}+\epsilon a_i^{(1)}+\cdots \right) ={}& \mathcal D J_i^{(0)} + \epsilon \left( \mathcal D J_i^{(1)} - \partial_xJ_{i-1}^{(0)} \right) \\
    &+ \epsilon^2 \left( \mathcal D J_i^{(2)} - \partial_xJ_{i-1}^{(1)} + \frac12\partial_{xx}J_{i-1}^{(0)} \right) +\cdots .
    \end{aligned}
    \label{eq:dms_conservation_expansion}
\end{equation}
For $\alpha<2$, matching at $\mathcal{O}(1)$ gives $\mathcal DJ_i^{(0)}=0$, and the leading-order PIN balances are
\begin{equation}
\label{eq:utg_dms_leading_pin}
    0 = \frac{\gamma}{2} \left(a_{i+1}^{(0)}+a_{i-1}^{(0)} \right) \left(1-2\bar p_i^{(0)} \right) - \delta\bar p_i^{(0)}, \qquad  0 = \gamma \left(a_{i+1}^{(0)}-a_{i-1}^{(0)} \right) \left(1-2\bar p_i^{(0)} \right) - \delta m_i^{(0)}.
\end{equation}
On the selected one-cell-periodic branch, $a_i^{(0)}=a^{(0)}$, $\bar p^{(0)}=a^{(0)}/\Lambda$, $m^{(0)}=J^{(0)}=0$, with $\Lambda=2a^{(0)}+\kappa$. The next PIN balances give
\begin{equation}
\label{eq:utg_dms_p1}
    \bar p^{(1)} = \frac{\kappa}{\Lambda^2} a^{(1)}, \qquad m^{(1)}=\frac{2}{\Lambda}a_x^{(0)},
\end{equation}
and, hence, \eqref{eq:utg_dms_J1}. The one-cell-periodic solvability condition at $\mathcal{O}(\epsilon^2)$ sets $\alpha=0$ and yields \eqref{eq:utg_dms_a0}. At the next order, with $D$ the effective diffusivity defined in \eqref{eq:utg_dms_J1},
\begin{equation}
    a_t^{(1)} = \partial_x \left[ D(a^{(0)})a_x^{(1)} + D'(a^{(0)})a_x^{(0)}a^{(1)} \right] = \partial_{xx} \left[ D(a^{(0)})a^{(1)} \right].
\label{eq:a1_equation}
\end{equation}
For $\epsilon$-independent initial data and periodic boundaries, $a^{(1)}=0$ is a solution, unique in the forward-diffusion regime. Continuing with the PIN balances and flux solvability gives the forced equation \eqref{eq:utg_dms_a2}, with coefficients
\begin{gather}
    \mathcal K[a] \coloneqq \frac{7D(a)-6}{12}a_{xxx} + \Pe   \frac{a(4a-\kappa)} {(2a+\kappa)^3} a_xa_{xx} + \Pe   \frac{\kappa(\kappa+8a)} {3(2a+\kappa)^4} a_x^3,
\label{eq:utg_dms_K}\\
    \Theta(a) \coloneqq \frac{a} {\delta(2a+\kappa)} \left[2-\frac{\kappa^2}{(2a+\kappa)^2} \right], \qquad \Xi(a) \coloneqq \frac{16a^3+24\kappa a^2+4\kappa^2a+\kappa^3 } {\delta(2a+\kappa)^4}.
\label{eq:utg_dms_Theta}
\end{gather}
In \eqref{eq:utg_dms_a2}, $\Theta$ and $\Xi$ multiply the time derivatives $a^{(0)}_{xt}$ and $a^{(0)}_xa^{(0)}_t$, which are known once $a^{(0)}$ has been found. Therefore \eqref{eq:utg_dms_a2} is a linear forced equation for $a^{(2)}$.
\subsection{Distinguished weak-pattern expansion}
\label{app:weak_pattern_details}

We derive the weak-pattern equation \eqref{eq:weak_pattern_pde} by identifying the first nonzero flux and its contribution to the conservation law. With $\eta=\sqrt\xi$, the distinguished scaling of \cref{sec:weak_pattern_derivation} is
\begin{equation}
    \eta=\sqrt{\xi}, \qquad Y_i=\eta i, \qquad S=\frac{\eta^4}{\epsilon^2}t, \qquad \mathrm{Pe}=\mathrm{Pe}_{\mathrm{crit},\infty}(1+\eta^2),
\end{equation}
and for the auxin we have
\begin{equation}
    a_i=\bar a+\eta^2 U(Y_i,S)+\eta^4 V(Y_i,S)+\mathcal{O}(\eta^6).
\end{equation}
Throughout this subsection, fields and derivatives written without an argument are evaluated at the cell coordinate $Y_i=\eta i$, and values in the neighbouring cells, at $Y_i\pm\eta$, are Taylor-expanded about $Y_i$. The PIN rates $\gamma$ and $\delta$ are fixed, positive and order unity. At the instability threshold,
\begin{equation}
    D(\bar a;\mathrm{Pe}_{\mathrm{crit},\infty})=0, \qquad \left.\partial_a D\right|_{(\bar a,\mathrm{Pe}_{\mathrm{crit},\infty})}=-\frac{2\kappa}{\bar a(2\bar a+\kappa)}=-2\beta,
\end{equation}
where $\beta$ is defined in \eqref{eq:D_near_onset}. Consequently,
\begin{equation}
    D\left(\bar a+\eta^2U;\mathrm{Pe}_{\mathrm{crit},\infty}(1+\eta^2)\right)=-\eta^2(1+2\beta U)+\mathcal{O}(\eta^4).
\end{equation}
The distance of $\Pe$ above the instability threshold $\Pe_{\mathrm{crit},\infty}$ of the homogeneous state and the local concentration perturbation therefore both modify the effective diffusivity at $\mathcal{O}(\eta^2)$. Expanding the PIN balances on this slow timescale, with $\Lambda=2\bar a+\kappa$ since $a^{(0)}=\bar a$, gives
\begin{equation} \begin{aligned}
    \bar p_i &= \frac{\bar a}{\Lambda}+\eta^2\frac{\kappa}{\Lambda^2}U+\eta^4\left[\frac{\kappa}{\Lambda^2}V+\frac{\kappa}{2\Lambda^2}U_{YY}-\frac{2\kappa}{\Lambda^3}U^2\right]+\mathcal{O}(\eta^6), \\ m_i &= \eta^3\frac{2}{\Lambda}U_Y+\eta^5\left[\frac{2}{\Lambda}V_Y+\frac{1}{3\Lambda}U_{YYY}-\frac{4}{\Lambda^2}UU_Y\right]+\mathcal{O}(\eta^7).
\end{aligned} \end{equation}
The mean membrane density responds to the concentration perturbation at $\mathcal{O}(\eta^2)$, whereas polarity first appears at $\mathcal{O}(\eta^3)$ because it depends on differences between neighbouring concentrations. Finite PIN relaxation enters beyond the orders displayed here, as explained below. To identify the flux cancellations, we separate the diffusive and PIN-mediated contributions:
\begin{equation}
    J_i=J_i^{\mathrm D}+J_i^{\mathrm{PIN}}, \qquad J_i^{\mathrm D}=a_i-a_{i+1}, \qquad J_i^{\mathrm{PIN}}=\mathrm{Pe}\left(a_i p_i^+-a_{i+1}p_{i+1}^-\right).
\end{equation}
The uniform background carries no net flux. Since the concentration perturbation is $\mathcal{O}(\eta^2)$ and a one-cell shift changes $Y$ by $\eta$, both contributions first appear at $\mathcal{O}(\eta^3)$; Taylor expansion about $Y_i$ gives
\begin{equation} \begin{aligned}
    J_i^{\mathrm D} &= -\eta^3 U_Y-\frac{\eta^4}{2}U_{YY}-\eta^5\left(V_Y+\frac16 U_{YYY}\right) \\ &\quad -\eta^6\left(\frac12 V_{YY}+\frac1{24}U_{YYYY}\right)+\mathcal{O}(\eta^7), \\ J_i^{\mathrm{PIN}} &= \eta^3 U_Y+\frac{\eta^4}{2}U_{YY}+\eta^5\left(V_Y+U_Y+2\beta UU_Y+\frac23 U_{YYY}\right) \\ &\quad +\eta^6\left[\frac12 V_{YY}+\frac12 U_{YY}+\beta\left(U_Y^2+UU_{YY}\right)+\frac7{24}U_{YYYY}\right]+\mathcal{O}(\eta^7).
\end{aligned} \end{equation}
The $\mathcal{O}(\eta^3)$ terms cancel because diffusive smoothing and up-the-gradient transport balance at criticality. Their $\mathcal{O}(\eta^4)$ spatial corrections also have equal but opposite coefficients and therefore cancel as well. The terms involving $V_Y$ and $V_{YY}$ also cancel, since they have the same coefficients as those involving $U_Y$ and $U_{YY}$. Adding the two flux contributions leaves
\begin{equation}
    J_i=\eta^5 F+\frac{\eta^6}{2}F_Y+\mathcal{O}(\eta^7), \qquad F:=U_Y+2\beta UU_Y+\frac12 U_{YYY}.
\end{equation}
The first two terms in $F$ arise from the distance above the threshold and the concentration dependence of the effective diffusivity, respectively. Both correspond to an $\mathcal{O}(\eta^2)$ change in diffusivity acting on $\mathcal{O}(\eta^3)$ concentration differences. The third term is the leading-order lattice correction: a third derivative in the Taylor expansion carries three powers of the cell step, giving $\eta^3a_{YYY}=\eta^5U_{YYY}+\cdots$. All three effects therefore contribute at $\mathcal{O}(\eta^5)$, giving \eqref{eq:weak_pattern_flux}.

The next term, $\eta^6F_Y/2$, appears because the interface flux is expressed using derivatives at the cell coordinate $Y_i$. Retaining it shows how the next cancellation occurs in the conservation law. The incoming and outgoing fluxes are evaluated $\eta$ apart in $Y$, so
\begin{equation} \begin{aligned}
    J_{i-1}-J_i &= \eta^5\left[F(Y_i-\eta,S)-F(Y_i,S)\right]  +\frac{\eta^6}{2}\left[F_Y(Y_i-\eta,S)-F_Y(Y_i,S)\right]+\mathcal{O}(\eta^8) \\ &= -\eta^6F_Y+\frac{\eta^7}{2}F_{YY}-\frac{\eta^7}{2}F_{YY}+\mathcal{O}(\eta^8) \\ &= -\eta^6F_Y+\mathcal{O}(\eta^8).
\end{aligned} \end{equation}
Here, the difference of the $\mathcal{O}(\eta^7)$ flux remainders is $\mathcal{O}(\eta^8)$ because their coefficients vary on the $Y$-scale. Thus, differencing the flux introduces one additional power of $\eta$, while the displayed $\mathcal{O}(\eta^7)$ contributions cancel. The time derivative enters at the same order. Since $\epsilon^2\partial_t=\eta^4\partial_S$,
\begin{equation}
    \epsilon^2\partial_t a_i=\eta^6U_S+\mathcal{O}(\eta^8).
\end{equation}
Equating the $\mathcal{O}(\eta^6)$ terms in $\epsilon^2\partial_t a_i=J_{i-1}-J_i$ therefore gives
\begin{equation}
    U_S=-F_Y=\partial_{YY}\left[-U-\beta U^2-\frac12 U_{YY}\right].
\end{equation}
Finally, finite PIN relaxation does not alter this leading-order balance. The perturbations in mean membrane PIN density and polarity are $\mathcal{O}(\eta^2)$ and $\mathcal{O}(\eta^3)$, respectively. Multiplication by the time-derivative factor $\eta^4$ therefore makes their time derivatives enter the PIN balances at $\mathcal{O}(\eta^6)$ and $\mathcal{O}(\eta^7)$. For fixed $\mathcal{O}(1)$ PIN rates, these generate finite-relaxation corrections at the same respective orders.

The mean-density correction enters the flux through $(a\bar p)_i-(a\bar p)_{i+1}$, introducing one further factor of $\eta$. The polarity correction enters through the average of $(am)_i$ and $(am)_{i+1}$, with no additional difference. Both therefore first modify the flux at $\mathcal{O}(\eta^7)$, beyond its leading-order $\mathcal{O}(\eta^5)$ terms. PIN consequently takes its quasi-steady value \eqref{eq:steady_pin} at the order retained in the weak-pattern equation \eqref{eq:weak_pattern_pde}. This slow-time expansion applies after any initial PIN-relaxation transient.

\subsection{Weakly nonlinear solvability}
\label{app:landau_details}

To derive the amplitude equation of \cref{sec:weak_pattern_bifurcation}, we expand the rescaled weak-pattern equation \eqref{eq:weak_pattern_fixed_domain} near $\theta_c=2\pi^2$, where its first admissible mode $k_c=2\pi$ is neutrally stable. We set $\theta=\theta_c+\rho^2\theta_2$, $\tau=\rho^2T$ and $W=\rho W_1+\rho^2W_2+\rho^3W_3+\cdots$, with zero mean at each order. The $\mathcal{O}(\rho)$ and $\mathcal{O}(\rho^2)$ problems give
\begin{align}
W_1&=C(\tau)e^{\iota k_cx}+\overline C(\tau)e^{-\iota k_cx},\nonumber\\
W_2&=\frac{2\beta}{3k_c^2}
\left(C^2e^{2\iota k_cx}+\overline C^{  2}e^{-2\iota k_cx}\right).
\label{eq:app-critical-harmonics}
\end{align}
The mean generated by the quadratic term is removed by $\partial_{xx}$, leaving only the second harmonic at $\mathcal{O}(\rho^2)$. Projecting the $\mathcal{O}(\rho^3)$ equation onto $e^{\iota k_cx}$ gives \eqref{eq:landau_weak_pattern}, whose positive cubic coefficient determines the local subcritical branch.

\section{A reconstituted continuum equation}
\label{reconstituted_PDE}
\Cref{sec:utg_dms_derivation} derives the continuum equations order by order, and \cref{sec:weak_pattern_continuum} replaces them near onset by \eqref{eq:weak_pattern_pde}. Neither can be evolved through the whole of pattern formation: the expansion of \cref{sec:utg_dms_derivation} fails once $D(\bar a) < 0$, and \eqref{eq:weak_pattern_pde} holds only while the pattern is weak. A single equation that can be solved numerically throughout would nevertheless be convenient, both for numerical simulations of large tissues and for model extensions such as including tissue growth. A common way to obtain such a PDE is to recombine the equations found at successive orders of $\epsilon$ into a single equation for the full field, a procedure known as \emph{reconstitution} \cite{Roberts1985reconstitution}. Relaxing the systematic coarse-graining of the main text, we combine the equations of \cref{sec:utg_dms_derivation} through $\mathcal O(\epsilon^2)$ into a single PDE in \cref{app:reconstitution_part}. We test it against the discrete model, first for small perturbations of the uniform steady state in \cref{model_comparison} and then for developed patterns in \cref{model_comparison2}.

\subsection{Reconstitution of the continuum model}
\label{app:reconstitution_part}

We seek an equation for the single field $a^{\mathrm R}(x,t)$ whose expansion in $\epsilon$,
\begin{equation}
\label{eq:reconstituted_field}
    a^{\mathrm R} \coloneqq a^{(0)} + \epsilon^2a^{(2)},
\end{equation}
has the same terms as \eqref{eq:utg_dms_auxin_expansion_final}. Following \cite{Roberts1985reconstitution}, we call such an equation a \emph{reconstitution} of \eqref{eq:utg_dms_auxin_expansion_final} to $\mathcal O(\epsilon^2)$ if substituting \eqref{eq:reconstituted_field} and collecting powers of $\epsilon$ recovers \eqref{eq:utg_dms_a0} at $\mathcal{O}(1)$ and \eqref{eq:utg_dms_a2} at $\mathcal{O}(\epsilon^2)$. To construct this reconstitution, we note that, for smooth profiles with uniformly bounded derivatives, the leading-order nonlinear flux expands as
\begin{align}
    D(a^{\mathrm R})a^{\mathrm R}_x &= D(a^{(0)})a_x^{(0)} + \epsilon^2 \left[     D(a^{(0)})a_x^{(2)}+D'(a^{(0)})a_x^{(0)}a^{(2)} \right] + \mathcal{O}(\epsilon^3).
\label{eq:reconstitution_flux_expansion}
\end{align}
It therefore already contains the linear terms of \eqref{eq:utg_dms_a2}. Replacing $a^{(0)}$ by $a^{\mathrm R}$ in the terms already multiplied by $\epsilon^2$ changes them only at higher order. Hence
\begin{equation}
\label{eq:reconstituted_implicit}
    a^{\mathrm R}_t - \epsilon^2\Pe   \partial_x \left[ \Theta(a^{\mathrm R})a^{\mathrm R}_{xt}-\Xi(a^{\mathrm R})a^{\mathrm R}_xa^{\mathrm R}_t \right] = \partial_x \left[ D(a^{\mathrm R})a^{\mathrm R}_x+\epsilon^2\mathcal K[a^{\mathrm R}] \right]
\end{equation}
is asymptotically consistent with the expansion of \eqref{eq:utg_dms_auxin_expansion_final} for $\epsilon k \ll 1$, in that it reproduces \eqref{eq:utg_dms_a0} and \eqref{eq:utg_dms_a2} order by order through $\mathcal{O}(\epsilon^2)$, with $D,\mathcal K,\Theta,\Xi$ defined in \eqref{eq:utg_dms_J1} and \eqref{eq:utg_dms_K}--\eqref{eq:utg_dms_Theta}. We call \eqref{eq:reconstituted_implicit} the \emph{reconstituted} PDE. It is not unique, since terms beyond $\mathcal{O}(\epsilon^2)$ are not fixed by this construction. Its consistency does not extend to fields whose derivatives
grow as $\epsilon \to 0$, such as spike cores, which are $\mathcal O(\epsilon)$ wide, so that $\epsilon k = \mathcal O(1)$ there.

The terms in $\Theta$ and $\Xi$ are the only ones that depend on how fast PIN relaxes: by \eqref{eq:utg_dms_Theta}, both are proportional to $1/\delta$ at fixed $\kappa$, and they vanish if PIN takes its quasi-steady value \eqref{eq:steady_pin} at every instant. Many models of auxin transport impose this quasi-steady allocation from the
outset \cite{smith2006plausible, bayer2009integration, bilsborough2011model}. Reconstituting such a model in the same way gives
\begin{equation}
\label{eq:qssa_cont_model}
    a^{\mathrm Q}_t=\partial_x\left[D(a^{\mathrm Q})a^{\mathrm Q}_x+\epsilon^2\mathcal K[a^{\mathrm Q}]\right],
\end{equation}
which we call the \emph{reconstituted QSSA} PDE. Comparing \eqref{eq:reconstituted_implicit} with \eqref{eq:qssa_cont_model} therefore isolates the effect of imposing the QSSA before coarse-graining: it is the continuum counterpart of the comparison of the discrete models in \cref{sec:qssa_validity}. \Cref{eq:reconstituted_implicit,eq:qssa_cont_model} are posed on the unit periodic domain with initial data $a^{\mathrm R}(x,0) = a^{\mathrm Q}(x,0) =a_{\mathrm{init}}(x)>0$, and their conservative form preserves the mean concentration $\bar a$. They have the same steady states, so any difference between them lies in their dynamics.

\subsection{Linear growth rates and damping of short waves}
\label{model_comparison}

We first compare the PDEs with the discrete model for small perturbations of the uniform steady state $a \equiv \bar a$, where the asymptotic ordering holds. Linearising \eqref{eq:reconstituted_implicit} and \eqref{eq:qssa_cont_model} about this state and seeking perturbations proportional to $\exp(\sigma t+\iota kx)$ gives
\begin{align}
    \sigma_{\mathrm R}(k) &=\frac{-D(\bar a)k^2+\epsilon^2B_4(\bar a)k^4} {1+\epsilon^2\Pe  \Theta(\bar a)k^2}, \qquad B_4(\bar a)\coloneqq\frac{7D(\bar a)-6}{12},
    \label{eq:reconstituted_dispersion}\\
    \sigma_{\mathrm Q}(k) &=-D(\bar a)k^2+\epsilon^2B_4(\bar a)k^4,
    \label{eq:reconstituted_qssa_dispersion}
\end{align}
where $\sigma_{\mathrm R}$ and $\sigma_{\mathrm Q}$ are the growth rates of the reconstituted and reconstituted QSSA PDEs, respectively.
Here, $k=2\pi n$, $n\in\mathbb Z$, is a tissue wavenumber, and $q = \epsilon k$ is the corresponding lattice wavenumber. For each $q$, the discrete model has three growth rates, the roots of \eqref{eq:cubic-dispersion-summary}, with coefficients given in \cref{app:linear_stability}. Two describe PIN relaxation: as $q \to 0$, their scaled growth rates $\epsilon^2 \sigma$ tend to $-\delta$ and $-(\delta + 2\gamma \bar a)$. The third, which we call the \emph{slow root}, vanishes at $q = 0$ because auxin is conserved, and describes the redistribution of auxin. Expanding the slow root about $q=0$ gives
\begin{equation}
\label{eq:reconstituted_discrete_slow_expansion}
    \sigma_{\mathrm{disc}}(k) =-D(\bar a)k^2 +\epsilon^2\left[B_4(\bar a)+\Pe  \Theta(\bar a)D(\bar a)\right]k^4 +\mathcal{O}(\epsilon^4k^6).
\end{equation}
Expanding \eqref{eq:reconstituted_dispersion} for small $\epsilon$ gives the same two terms, whereas \eqref{eq:reconstituted_qssa_dispersion} lacks the term $\epsilon^2 \Pe   \Theta(\bar a)D(\bar a) k^4$. At fixed $k$, the reconstituted PDE therefore has growth-rate error $\mathcal{O}(\epsilon^4)$, whereas the reconstituted QSSA PDE generically has error $\mathcal{O}(\epsilon^2)$.

\begin{figure}[h!]
\centering
\includegraphics[width=\linewidth]{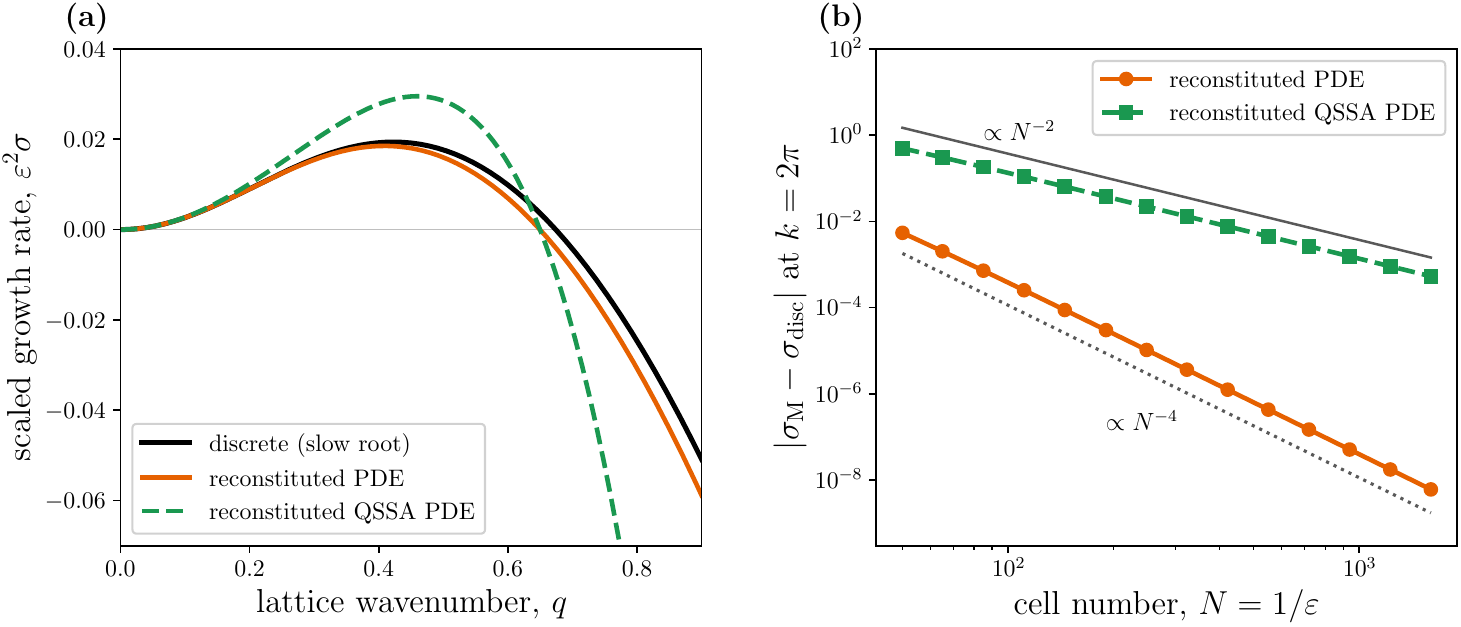}%
\caption{\textbf{Long-wave accuracy of the reconstituted PDEs \eqref{eq:reconstituted_implicit}--\eqref{eq:qssa_cont_model}.} Parameters are $(\gamma,\delta,\bar a,\Pe)=(1,1,2,4)$. \textbf{(a)} Scaled growth rate $\epsilon^2\sigma$ against lattice wavenumber $q$: slow root of \eqref{eq:cubic-dispersion-summary} (black) and the reconstituted (orange) and reconstituted QSSA (green) growth rates \eqref{eq:reconstituted_dispersion}--\eqref{eq:reconstituted_qssa_dispersion} with $k=q/\epsilon$. \textbf{(b)} Absolute growth-rate error at the fixed tissue wavenumber $k=2\pi$, for $50\leq N\leq1600$. The reference lines indicate $N^{-4}$ and $N^{-2}$ decay, as predicted by \eqref{eq:reconstituted_discrete_slow_expansion}.}
\label{fig:reconstituted_linear_validation}
\end{figure}

\Cref{fig:reconstituted_linear_validation} makes this comparison graphically at $(\gamma,\delta,\bar a,\Pe )=(1,1,2,4)$. These values give $\Pe > \Pe_{\mathrm{crit},\infty}$, so the uniform state is unstable to long waves with $D(\bar a) < 0$ and the comparison includes a band of unstable modes. \Cref{fig:reconstituted_linear_validation}(a) compares the slow root with the two continuum dispersion relations as functions of the lattice wavenumber: the reconstituted PDE follows the slow root across the unstable band, whereas the reconstituted QSSA PDE overestimates the growth rate. To measure the convergence rates with $\epsilon$, \cref{fig:reconstituted_linear_validation}(b) keeps the tissue mode $n=1$ fixed while increasing $N$, so that $q=2\pi/N\to0$. The observed $N^{-4}$ and $N^{-2}$ errors agree with \eqref{eq:reconstituted_discrete_slow_expansion}.

The growth rates of the two PDEs are related by
\begin{equation}
\label{eq:retardation}
    \sigma_{\mathrm R}(k) =\frac{\sigma_{\mathrm Q}(k)} {1+\epsilon^2\Pe  \Theta(\bar a)k^2}.
\end{equation}
Since $\Theta(\bar a) > 0$, the finite-speed PIN relaxation terms reduce the magnitude of each nonzero modal growth or decay rate. We therefore expect the reconstituted QSSA PDE to form patterns earlier than the reconstituted
PDE, as the discrete QSSA model does in \cref{sec:qssa_validity}.

Beyond the point at which the leading-order equation \eqref{eq:utg_dms_a0} becomes backward parabolic, where $D<0$, the PDEs can be evolved numerically only if their $\mathcal{O}(\epsilon^2)$ fourth-derivative terms damp short waves. For the uniform state, this is determined by the sign of $B_4(\bar a)$ in \eqref{eq:reconstituted_dispersion}--\eqref{eq:reconstituted_qssa_dispersion}: as $k\to\infty$, $\sigma_{\mathrm Q}\sim\epsilon^2B_4(\bar a)k^4$ and, since $\Theta(\bar a)>0$, $\sigma_{\mathrm R}\sim B_4(\bar a)k^2/(\Pe\,\Theta(\bar a))$. Short waves therefore decay if and only if $B_4(\bar a)<0$. For $\Pe>2/7$, which includes every P\'eclet number at which patterns form, this is equivalent to
\begin{equation}\label{eq:local_regularisation_condition}
\bar a > a_* = \frac{\kappa}{\sqrt{14\Pe}-2}.
\end{equation}
Once spikes have formed, auxin is lowest in the troughs between them. These troughs are nearly uniform over many cells, at a level just above $a_c=\kappa/(\Pe-2)$ (see \eqref{eq:trough_composite}). We assume that \eqref{eq:local_regularisation_condition} applies with $\bar a$ replaced by the trough level. Since $B_4$ decreases with $a$, short waves decay in the troughs if
\begin{equation}\label{eq:B4_at_ac}
B_4(a_c)=\frac{\Pe-14}{12\Pe}<0,
\end{equation}
that is, for $2<\Pe<14$. The spike cores are not uniform, so we tested them numerically. We found that the largest growth rate stays bounded as the grid is refined if the profile exceeds $a_*$ everywhere, but grows without bound if it falls below $a_*$ anywhere. In every computation below, we checked that $a^{\mathrm R}(x,t)>a_*$, and likewise for $a^{\mathrm Q}$. This is a guide rather than a guarantee: it assumes that the troughs stay close to $a_c$, and that they are sufficiently flat for us to linearise the PDE.

\subsection{Comparison with the discrete model}
\label{model_comparison2}

The linear comparison does not show how the PDEs behave once patterns develop, which is where a single equation would be useful, since neither \eqref{eq:utg_dms_a0}, \eqref{eq:utg_dms_a2} nor \eqref{eq:weak_pattern_pde} applies here. We therefore compare their nonlinear solutions numerically with the discrete model. We solve the PDEs using the method of lines, using finite differences on a fine periodic grid and a backward-differentiation timestepping scheme. For \eqref{eq:reconstituted_implicit}, the linear system multiplying $a^{\mathrm R}_t$ is solved at each step. The discrete model starts from the same data and parameter values, namely $\gamma=\delta=1$, $\bar a=2$, $\Pe  =4$ and $N=200$. For the reference trajectories, we checked that \eqref{eq:local_regularisation_condition} held throughout the computations.

For $\mathrm M\in\{\mathrm R,\mathrm Q\}$, let $\boldsymbol a^{\mathrm M}(t)$ denote the corresponding continuum field sampled at $x_i=\epsilon i$, and let $\boldsymbol a^{\mathrm{disc}}(t)=(a_i(t))_{i=1}^N$. We define the error metrics
\begin{equation}
\label{eq:reconstituted_profile_errors}
    e_{\mathrm M}(t)
    \coloneqq\frac{\left\|\boldsymbol a^{\mathrm M}(t)-\boldsymbol a^{\mathrm{disc}}(t)\right\|_2}
    {\left\|\boldsymbol a^{\mathrm{disc}}(t)\right\|_2},
    \qquad
    E_{\mathrm M}(T)\coloneqq\frac1T\int_0^T e_{\mathrm M}(t)  dt.
\end{equation}
These measure the discrepancy between trajectories and is sensitive to both the spike locations and the timing of pattern formation and coarsening.

\begin{figure}[h!]
\centering
\includegraphics[width=\linewidth]{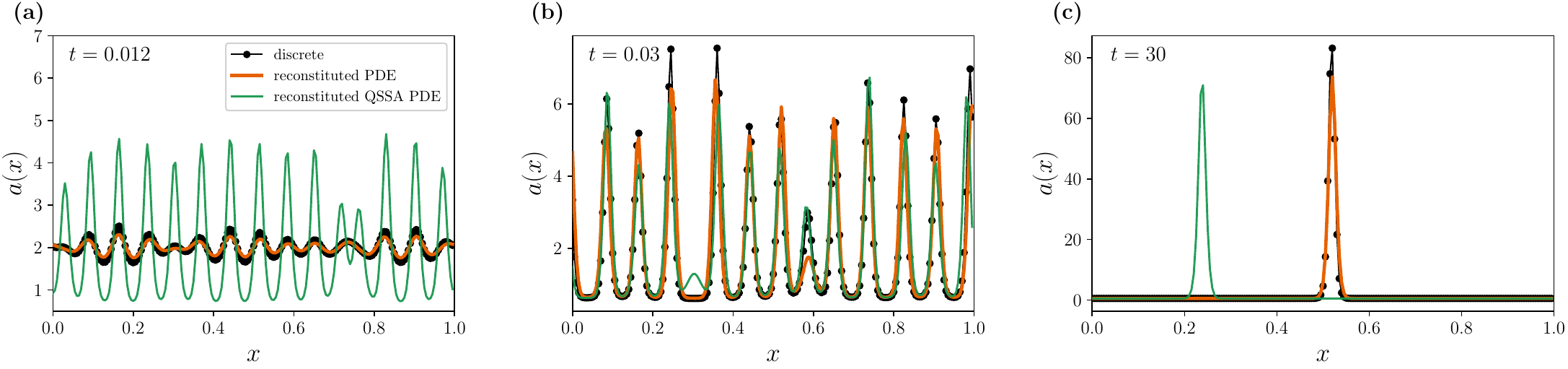}%
\caption{\textbf{Discrete and reconstituted continuum solutions.} Profiles at \textbf{(a)} $t=0.012$, \textbf{(b)} $0.03$ and \textbf{(c)} $30$, representing early growth, saturation and a late single spike, respectively. Black markers denote the discrete solution of \eqref{model_nd}; orange and green denote the reconstituted PDE \eqref{eq:reconstituted_implicit} and reconstituted QSSA PDE \eqref{eq:qssa_cont_model}, sampled at cell centres. Parameters are $\Pe=4$, $\gamma=\delta=1$, $\bar a=2$ and $\epsilon=1/200$. All three start from $a_i=\bar a+10^{-4}\xi_i$, with independent standard normal $\xi_i$ (interpolated linearly for the PDEs), and the discrete model starts with no membrane PIN.}
\label{fig:comparison_cont_vs_discrete}
\end{figure}

\Cref{fig:comparison_cont_vs_discrete} shows that the reconstituted QSSA PDE forms its pattern earlier than the discrete model and the reconstituted PDE, as \eqref{eq:retardation} predicted. Nevertheless, both PDEs give saturated, spiked profiles close to the discrete one, as shown in \cref{fig:comparison_cont_vs_discrete}(b). At late times, in \cref{fig:comparison_cont_vs_discrete}(c), the reconstituted and discrete spikes coincide, while the reconstituted QSSA spike sits at a different location.

This agreement should be treated with caution. The narrow spike cores have width $\mathcal{O}(\epsilon)$, so their derivatives are not uniformly bounded in the long-wave limit. Inside a spike core, the highest derivatives, derived as an $\mathcal O(\epsilon^2)$ correction, are amplified and balance the otherwise leading-order terms. The agreement in this regime lies outside the regime $\epsilon k \ll 1$ in which the reconstituted PDE is asymptotically consistent, and is a numerical observation rather than a consequence of the derivation.

\begin{figure}[h!]
\centering
\includegraphics[width=\linewidth]{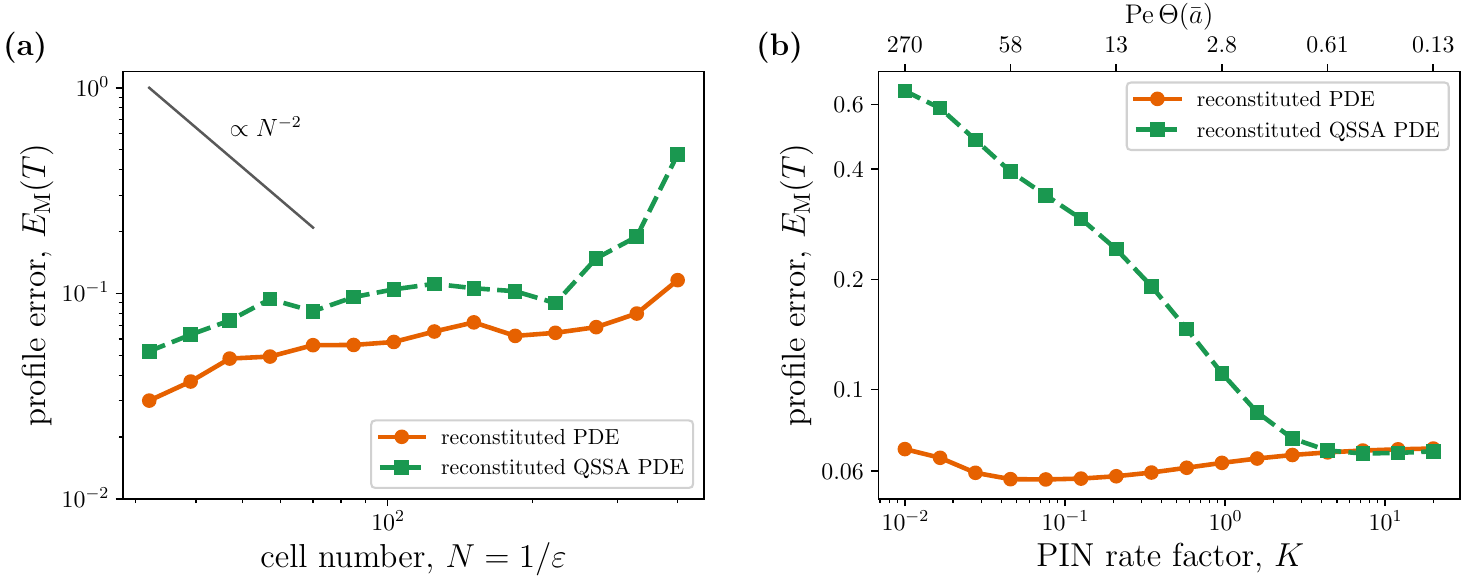}%
\caption{\textbf{Nonlinear profile errors of the reconstituted PDEs \eqref{eq:reconstituted_implicit}--\eqref{eq:qssa_cont_model}.} Orange and green curves show the reconstituted and reconstituted QSSA PDEs, respectively, for $\Pe = 3$, $\bar a = 4$. \textbf{(a)} Time-averaged relative profile error \eqref{eq:reconstituted_profile_errors} over $T=0.7$ as $N=1/\epsilon$ increases, with $\gamma = \delta = 1$; the reference line indicates $N^{-2}$ decay. \textbf{(b)} Profile errors at fixed $\epsilon=1/120$, varying the PIN allocation and deallocation rate multiplier $K$ with $(\gamma,\delta)=K(1,1)$, as in \eqref{eq:qssa_K_scaling}, and fixed $\kappa$. The upper axis gives $\Pe\Theta(\bar a)$, with $\Theta$ defined in \eqref{eq:utg_dms_Theta}.}
\label{fig:validity}
\end{figure}

To test whether the nonlinear agreement improves as the cells become smaller, or the tissue bigger, we compare the error between the reconstituted PDEs and the discrete model for different values of $\epsilon$. If the asymptotic ordering applied, the nonlinear errors would also decrease as the cells become smaller. \Cref{fig:validity}(a) shows no $\mathcal{O}(\epsilon^2)$ decay of the profile error as $N$ increases. This does not contradict the fixed-wavelength linear comparison in \cref{fig:reconstituted_linear_validation}: the sharply patterned trajectories do not satisfy the smoothness assumption used in deriving \eqref{eq:utg_dms_a0} and \eqref{eq:utg_dms_a2}. In addition, increasing $N$ at fixed tissue time $T$ increases the elapsed cell-scale time $T/\epsilon^2$, so larger $N$ compares
later stages of coarsening. Numerical error does not explain this
trend: doubling the PDE grid and tightening the solver tolerances a hundredfold do not change these errors.

Finally, to separate the effect of PIN lag from that of spatial truncation, we vary the PIN allocation and deallocation rates as in \cref{sec:qssa_validity}. Scaling both PIN rates as in \eqref{eq:qssa_K_scaling} leaves $\kappa$, $D$, $\mathcal K$ and the quasi-steady PIN allocation unchanged, while both $\Theta$ and $\Xi$ scale as $K^{-1}$. For fields whose relevant derivatives remain uniformly bounded, the reconstituted PDE therefore formally reduces to the reconstituted QSSA PDE as $K\to\infty$. \Cref{fig:validity}(b) shows the two profile errors approaching one another and becoming visually indistinguishable near $K=4$ in this example. Their common discrepancy from the discrete solution need not vanish, since eliminating PIN lag does not eliminate spatial truncation error.

In summary, the reconstituted PDE  is asymptotically consistent with the expansion of \cref{sec:utg_dms_derivation} through $\mathcal O(\epsilon^2)$ for $\epsilon k \ll 1$. It reproduces the pattern growth rate of the discrete model to $\mathcal O(\epsilon^4)$ at fixed wavenumber, whereas the reconstituted QSSA PDE misses the $\mathcal O(\epsilon^2)$ contribution of PIN relaxation. Numerically, the reconstituted PDE also remains close to the discrete model in the strong-spike regime. However, this agreement lies outside the asymptotically consistent regime $\epsilon k \ll 1$: the error does not decrease as $\epsilon$ decreases, and inside spike cores the $\mathcal O(\epsilon^2)$ terms balance the leading-order ones. Whether the
reconstituted PDE is valid in this regime remains open. As for the discrete models of \cref{sec:qssa_validity}, imposing the QSSA makes patterns form earlier, and the errors of the two PDEs coincide only when PIN relaxes fast enough to its quasi-steady value. The controlled continuum description close to onset remains \eqref{eq:weak_pattern_pde}, while the cell-scale structure of strong spikes is supplied by the discrete analysis in \cref{cell_scale_spike}.

\section{Closed-form solution of the inner spike equation}
\label{app:inner-equation}
With the assumptions of \cref{spike_profile}, the inner equation for the peak-normalised profile $U_j = a_{i_\star + j} / A$ is
\begin{equation}\label{eq:app-inner}
    \frac{1}{U_j}  -  \frac{\Pe  }{U_{j-1} + U_{j+1}}  =  C_1, \qquad j \in \mathbb{Z},
\end{equation}
with $U_0=1$, $U_j=U_{-j}$ and $U_j\to0$ as $|j|\to\infty$. Its small-$U_j$ tail satisfies $U_{j-1}+U_{j+1}=\Pe  U_j+\mathcal{O}(U_j^2)$. The characteristic roots of this linearised difference equation are
\begin{equation}\label{eq:app-lambda-roots}
    \lambda_{\pm}  =  \tfrac{1}{2}\Bigl(\Pe   \pm \sqrt{\Pe  ^2 - 4}\Bigr).
\end{equation}
For $\Pe>2$ both roots are real and positive, and $\lambda_+\lambda_-=1$, so $\lambda_-<1<\lambda_+$. Since $U_j\to0$ as $j\to\infty$, the tail decays like $\lambda_-^j$, and so we set $\lambda=\lambda_-\in(0,1)$. Define $L_j=\lambda^j+\lambda^{-j}$, so that $L_0=2$ and $L_j=L_{-j}$. The identities
\begin{equation}
L_{j-1}+L_{j+1}=\Pe  L_j,\qquad
L_{j-1}L_{j+1}=L_j^2+(\Pe  ^2-4)
\label{eq:app-Lj-identities}
\end{equation}
follow from $\lambda+\lambda^{-1}=\Pe  $. To capture spiked solutions, we adopt the symmetric decaying ansatz
\begin{equation}\label{eq:app-ansatz}
    U_j = \frac{k}{L_j + c}.
\end{equation}
Substitution into \eqref{eq:app-inner}, using \eqref{eq:app-Lj-identities}, and equating coefficients of $L_j$ gives
\begin{subequations}\label{eq:app-coefs}
\begin{align}
    C_1 k \Pe   &= c(2 + \Pe   - \Pe  ^2), \label{eq:app-coefs-1}\\
    2  C_1  k  c  &=  c^2  (2 - \Pe  )  -  \Pe    (\Pe  ^2 - 4). \label{eq:app-coefs-2}
\end{align}
\end{subequations}
Eliminating $C_1k$ yields $c^2=\Pe  ^2$. The choice $c=-\Pe  $ is singular at $j=\pm1$, so we take $c=\Pe  $; peak normalisation then fixes $k=\Pe  +2$. Consequently,
\begin{equation}\label{eq:app-U-closed}
    U_j  =  \frac{\Pe   + 2}{\lambda^j + \lambda^{-j} + \Pe  }, \qquad
    \lambda  =  \tfrac{1}{2}\bigl(\Pe   - \sqrt{\Pe  ^2 - 4}\bigr), \qquad
    C_1  =  -\frac{(\Pe  -2)(\Pe  +1)}{\Pe  +2},
\end{equation}
as in \eqref{eq:spike_profile}. This corresponds to a symmetric spike profile with geometrically decaying tails.

\section{Spike area and finite-domain fold}
\label{app_S_evaluation}
This section completes two steps of the spike-amplitude analysis: we first evaluate the area $\mathcal S$ of the normalised spike profile \eqref{eq:spike_profile}, which enters the mass balance \eqref{eq:single_spike_mass}, and then find where the two roots of the amplitude equation \eqref{eq:amplitude_quadratic} coalesce, which gives the fold shift \eqref{eq:fold_shift}.

\subsection{Closed-form area}

Writing $\lambda=e^{-\chi}$, $\chi>0$, gives $2\cosh\chi=\Pe  $ and the spike area as
\begin{equation}\label{eq:app-S-hyperbolic}
    \mathcal S  =  (\cosh\chi + 1)\sum_{j=-\infty}^{\infty}\frac{1}{\cosh(j\chi) + \cosh\chi}.
\end{equation}
The summand has the telescoping form
\begin{equation}\label{eq:app-tanh-identity}
    \frac{1}{\cosh(j\chi) + \cosh\chi}
     =  \frac{1}{2\sinh\chi}  \Bigl[\tanh\!\tfrac{(j+1)\chi}{2}  -  \tanh\!\tfrac{(j-1)\chi}{2}\Bigr].
\end{equation}
For $T_j=\tanh(j\chi/2)$, summation of $T_{j+1}-T_{j-1}$ over $|j|\leq M$ leaves $T_M+T_{M+1}-T_{-M-1}-T_{-M}$, with a limiting value of $4$ as $M\to\infty$. Including the factor $1/(2\sinh\chi)$, the sum in \eqref{eq:app-S-hyperbolic} is $2/\sinh\chi$. The half-angle identity therefore gives
\begin{equation}
\mathcal S=2\coth(\chi/2)
=2\sqrt{\frac{\Pe  +2}{\Pe  -2}},
\qquad
\mathcal S B=2a_c^2\frac{\Pe  (\Pe  +1)}{\sqrt{\Pe  ^2-4}}.
\label{eq:app-S-closed}
\end{equation}

\subsection{Amplitude roots and fold shift}
\label{app:fold_details}

Set $\Delta_N=\bar a-(1-\mathcal S/N)a_c$. The mass-balance quadratic \eqref{eq:amplitude_quadratic} has roots
\begin{equation}
    A_\pm = \frac{N}{2\mathcal S} \left[ \Delta_N \pm \sqrt{ \Delta_N^2 - \frac{4\mathcal S}{N} \left( 1-\frac{\mathcal S}{N} \right)B } \right],
\label{eq:amplitude_roots}
\end{equation}
which coalesce when
\begin{equation}
    \left[ \bar a - \left( 1-\frac{\mathcal S}{N} \right) a_c(\Pe  _{\mathrm{fold}}) \right]^2 = \frac{4\mathcal S}{N} \left( 1-\frac{\mathcal S}{N} \right) B(\Pe  _{\mathrm{fold}}).
\label{eq:fold_condition}
\end{equation}
Each of $\mathcal S,a_c,B$ in this condition is evaluated at the fold. As $N\to\infty$, it gives $a_c(\Pe  _{\mathrm{th}})=\bar a$.  Both roots $A_\pm$ are positive only when $\bar a-(1-\mathcal S/N)a_c>0$, so we take the positive square root of \eqref{eq:fold_condition}. Writing $h=\Pe_{\mathrm{fold}}-\Pe_{\mathrm{th}}$ and using $\bar a-a_c\approx|a_c'(\Pe_{\mathrm{th}})|\,h$, since $a_c$ decreases with $\Pe$, the leading-order balance is
\begin{equation*}
|a_c'(\Pe_{\mathrm{th}})|\,h\sim2\sqrt{\frac{\mathcal S_{\mathrm{th}}B_{\mathrm{th}}}{N}},
\end{equation*}
which gives \eqref{eq:fold_shift}, with $h>0$. This expansion keeps the trough correction $B/A$ of \eqref{eq:trough_composite}. Although $B/A$ vanishes as $N\to\infty$, it cannot be dropped here: at the fold $A=\mathcal{O}(\sqrt N)$, so $B/A$ is $\mathcal{O}(N^{-1/2})$, the same order as $\bar a-a_c$. Without it, \eqref{eq:single_spike_mass} is linear in $A$ and has no fold. Both roots remain within the large-amplitude construction near coalescence, whereas the lower root becomes $\mathcal{O}(1)$ farther away from the fold point.

\section{Validity of the PIN quasi-steady-state approximation}
\label{sec:qssa_validity}
In \cref{sec:continuous_model,cell_scale_spike}, the PIN dynamics were eliminated in three regimes, each for a different reason. At steady state, the algebraic PIN relation \eqref{eq:steady_pin} is exact. During strong-spike interaction, the spike amplitude changes on the timescale of \eqref{eq:coarsening_timescale}, much longer than the PIN relaxation time. Near onset, the weak-pattern flux is $\mathcal{O}(\eta^5)$ for $\eta \ll 1$, whereas finite-speed PIN relaxation first enters at $\mathcal{O}(\eta^7)$. These arguments justify the QSSA for the PIN in these three regimes. They do not establish its accuracy during formation of spikes far above onset, before slow coarsening begins. The accuracy of the QSSA during this stage also matters beyond this model, since several models of auxin transport impose quasi-steady PIN allocation from the outset \cite{smith2006plausible,bayer2009integration,bilsborough2011model}. In this section, we therefore ask how imposing the QSSA affects pattern formation far above onset.

To vary how fast PIN relaxes to its quasi-steady value \eqref{eq:steady_pin}, without changing that value, we multiply both PIN rates by a common factor $K$,
\begin{equation}
    \gamma=K\gamma_0, \qquad \delta=K\delta_0,
\label{eq:qssa_K_scaling}
\end{equation}
holding $\kappa=\delta/\gamma=\delta_0/\gamma_0$ fixed and varying the control parameter $K$. Increasing $K$ accelerates recruitment and removal while preserving the steady PIN relation \eqref{eq:steady_pin}, instability threshold \eqref{eq:Pe-crit-analytical} and strong-spike trough value \eqref{eq:trough_composite}, all of which depend on $\gamma$ and $\delta$ only through their ratio $\kappa$. The QSSA corresponds to the formal limit $K\to\infty$. We take $\bar a  = \kappa = 1$ and $\gamma_0 = \delta_0 = 1$, so that $K = 1$ is the reference case of the main text. The PIN rates estimated in \cref{nondimensionalisation} correspond to $K$ between about $5 \times 10^{-3} $ and $37$, so slow relaxation, with $K \ll 1$, is biologically plausible.

\begin{figure}[h!]
  \centering
  \includegraphics[width=\textwidth]{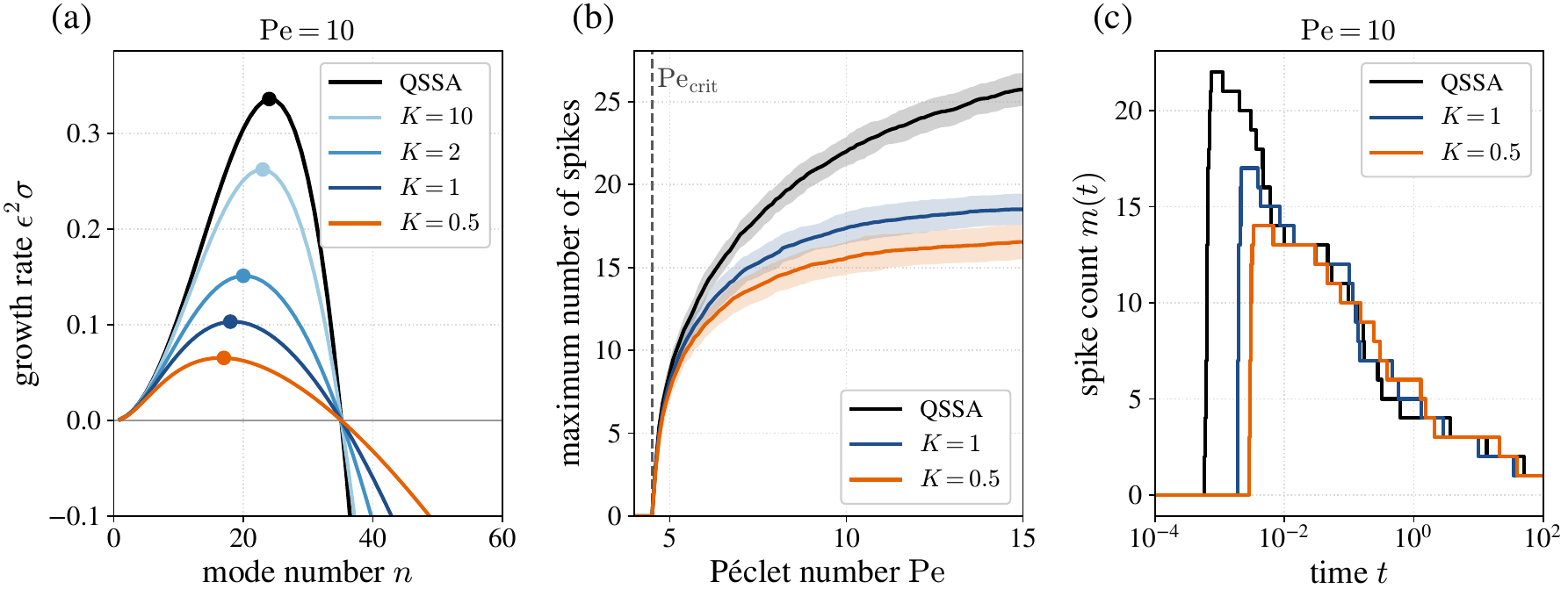}%
    \caption{\textbf{PIN relaxation rate and spike selection}, for $\bar a=\kappa=1$, $\gamma=\delta=K$, as in \eqref{eq:qssa_K_scaling}, and $N=200$. \textbf{(a)} Growth rate $\epsilon^2\sigma$ at $\Pe=10$, the largest root of \eqref{eq:cubic-dispersion-summary}, for finite $K$ (colours) and in the QSSA limit $K\to\infty$ (black). Faster PIN relaxation increases growth rates in the unstable band. \textbf{(b)} Maximum spike count in simulations of the full model \eqref{model_nd} and the QSSA model, with PIN given by \eqref{eq:steady_pin}. Each simulation starts from the homogeneous state with PIN at its quasi-steady value, plus independent random auxin perturbations of standard deviation $10^{-3}$ in each cell. All models start from the same $100$ random initial conditions at each $\Pe$, sampled in steps of $0.1$. Lines show the mean of the maximum count over these initial conditions. Shading denotes one standard deviation either side of the mean. The dashed line marks $\Pe_{\mathrm{crit}}$ given by \eqref{eq:Pe-crit-analytical}. Faster PIN relaxation (high $K$) yields more initial spikes away from onset. \textbf{(c)} Spike count $m(t)$ at $\Pe=10$ for one of these initial conditions, until a single spike remains. The QSSA model forms more spikes, about three times earlier, and then coarsens faster. Spikes are local maxima above $2\bar a$.}
  \label{fig:qssa_selection}
\end{figure}

We first ask how fast PIN relaxation (large $K$) affects the growth of small perturbations of the homogeneous state, far above onset. The dispersion relation \eqref{eq:cubic-dispersion-summary} of \cref{near_onset} holds for any positive PIN rates. Its largest root is the growth rate $\epsilon^2\sigma$ of the auxin perturbation, and it tends to the growth rate of the QSSA model as $K\to\infty$. \Cref{fig:qssa_selection}(a) shows the growth rates at $\Pe = 10$, for several values of $K$ and for the QSSA. Long waves ($k_n = 2\pi n/N \ll1$) grow at the same rate for every $K$, as the weak-pattern analysis in \cref{sec:weak_pattern_continuum} predicts. The band of unstable modes is the same for every $K$, because a mode that neither grows nor decays lets PIN reach its quasi-steady value. In the unstable band, faster PIN allocation and deallocation raise the growth rates. For a growing perturbation, finite-speed PIN relaxation delays the establishment of polarity and therefore weakens the up-the-gradient feedback relative to the QSSA.

To test how this increase in linear growth for the QSSA reduction affects nonlinear spike formation, we simulate the full model for different values of $K$ and its QSSA reduction from identical small random perturbations of the homogeneous state, with PIN initially at its quasi-steady value. In \cref{fig:qssa_selection}(b), we show the mean, over $100$ simulations, of the maximum spike count reached in each simulation as a function of $\Pe$. Below $\Pe_{\mathrm{crit}}$, the perturbations decay and no spikes form, in agreement with the linear analysis of \cref{near_onset}. Just above onset, initial spike counts of the full model with $K = 0.5$, $K=1$ and its QSSA reduction agree closely. Far above onset, the QSSA forms many more spikes than the full model. We next examine whether this difference persists during coarsening.

In \cref{fig:qssa_selection}(c), we follow the spike count in time at $\Pe = 10$ (far above onset) for one realisation, from formation of the spikes through coarsening to a single spike. The QSSA model gives more spikes, and its spikes form about three times earlier than the full model with $K=1$. Reducing $K$ further delays spike formation and reduces the number of spikes formed. The denser pattern obtained with the QSSA reduction then coarsens faster, as predicted by the shorter interaction timescale for smaller, more closely spaced spikes of \cref{sec:spike_coarsening}. By $t = 0.01$, all three runs hold $13$ or $14$ spikes and subsequently follow the same coarsening cascade. Indeed, once strong, well-separated spikes are established and PIN relaxation is fast compared with their interaction, the same leading-order spike-amplitude equation \eqref{eq:amplitude_ode_potential} applies. Despite their different early patterns, the three runs shown reach a single spike at similar times.

The QSSA is therefore justified where the asymptotic arguments of \cref{sec:continuous_model,cell_scale_spike} apply: near onset, at steady state and during slow coarsening. Far above onset, it overestimates the initial spike count and makes spike formation quicker, because instantaneous PIN allocation overestimates the growth of short-wavelength auxin perturbations. These differences are transient: $t = 0.01$ is less than a thousandth of the time taken to reach a single spike. For the example of \cref{dynamics}, with $N = 200$ cells of length $10\,\mu\mathrm{m}$, it is about 20 minutes, whereas reaching a single spike takes about two months. Slower PIN relaxation, with $K \ll 1$, delays spike formation further and so lengthens this transient. When the initial number and spacing of auxin maxima are the quantities of interest, finite PIN relaxation should therefore be retained in this regime. Still, the leading-order strong-spike profile \eqref{eq:spike_profile} and interaction law \eqref{eq:amplitude_ode_potential} remain independent of $K$, so the QSSA reduction is sufficient to study leading-order structures of the pattern. In \cref{discussion}, we contrast this with the with-the-flux model of Part 2, in which PIN dynamics can alter the leading-order dynamics.

\end{document}